\documentclass[11pt]{article}

\usepackage[T1]{fontenc}
\usepackage{lmodern}
\usepackage[margin=1in]{geometry}
\usepackage{amsmath,amssymb,amsthm,mathtools}
\usepackage{thm-restate}
\makeatletter
\@ifundefined{newcounteralias}{}{%
  \renewcommand\thmt@autorefsetup{\@xa\def\csname\thmt@envname autorefname\@xa\endcsname\@xa{\thmt@thmname}}%
}
\makeatother
\usepackage{enumitem}
\setlist{topsep=5pt,itemsep=3pt}
\usepackage{microtype}
\usepackage{todonotes}
\usepackage{xcolor}
\usepackage{framed}
\usepackage{booktabs}
\usepackage{tikz}
\usetikzlibrary{calc}
\usepackage{algorithm}
\usepackage[noend]{algpseudocode}
\algrenewcommand{\algorithmicrequire}{\textbf{Input:}}
\algrenewcommand{\algorithmicensure}{\textbf{Output:}}
\usepackage[colorlinks=true,linkcolor=blue!55!black,citecolor=blue!55!black,urlcolor=blue!55!black]{hyperref}
\usepackage[nameinlink,noabbrev,capitalise]{cleveref}

\usepackage{color-edits}
\addauthor[Sina]{sina}{magenta}

\makeatletter
\def\theHALG@line{\thealgorithm.\arabic{ALG@line}}
\makeatother

\numberwithin{equation}{section}
\newtheorem{theorem}{Theorem}[section]
\newtheorem{lemma}[theorem]{Lemma}
\newtheorem{corollary}[theorem]{Corollary}
\newtheorem{claim}[theorem]{Claim}
\theoremstyle{definition}
\newtheorem{definition}[theorem]{Definition}
\theoremstyle{remark}

\newcounter{algo}
\crefname{algo}{Algorithm}{Algorithms}

\newlist{steps}{enumerate}{1}
\setlist[steps]{label=\arabic*.,ref=\arabic*,leftmargin=2em,topsep=3pt,itemsep=2pt}
\crefname{stepsi}{Line}{Lines}

\DeclareMathOperator{\obj}{obj}
\DeclareMathOperator{\opt}{opt}
\DeclareMathOperator{\cost}{cost}

\DeclareMathOperator{\wt}{wt}
\DeclareMathOperator{\refr}{ref}
\DeclareMathOperator{\sgn}{sgn}
\DeclareMathOperator{\Var}{Var}

\newcommand{\CC}{\textup{\textsc{Correlation Clustering}}}
\newcommand{\E}{\mathbb{E}}
\newcommand{\eps}{\varepsilon}

\newcommand{\md}{\mathrm{mid}}

\newcommand{\cl}{\mathcal{C}}
\newcommand{\1}{\mathbf{1}}
\newcommand{\sv}{\mathbf{s}}
\newcommand{\gv}{\mathbf{g}}

\newcommand{\pe}{$+$edge}
\newcommand{\pes}{$+$edges}
\newcommand{\me}{$-$edge}
\newcommand{\mes}{$-$edges}
\newcommand{\isneg}[1]{\nu_{#1}}

\title{Correlation Clustering Beyond the Integrality Gap of the Cluster LP}
\author{
Sina Azizeddin\thanks{Sharif University of Technology, Iran, sina.azizeddin@gmail.com}
\and
Evangelos Kipouridis\thanks{Max Planck Institute for Informatics \&  Saarland Informatics Campus, Saarbrücken, Germany,
kipouridis@mpi-inf.mpg.de} 
}
\date{}

\begin{document}

\maketitle

\begin{abstract}
In the \CC{} problem, the input is a complete graph whose edges are labeled $+$ or $-$, and the output is a clustering (partition of the nodes) that minimizes the number of disagreements (\pes{} between clusters and \mes{} within clusters).
Its best known published approximation comes from Cao, Cohen-Addad, Lee, Li, Newman, and Vogl
(STOC~2024), who obtained a $(1.485+\varepsilon)$-approximation by rounding the cluster LP.
In the same paper, they prove that the integrality gap of the cluster LP is at least $4/3$.

In this work, we show that the integrality gap of the cluster LP is exactly $4/3$.
We then introduce the sign SDP, a novel SDP relaxation for Correlation Clustering that allows us to obtain a $(4/3-10^{-63})$-approximation.

Regarding techniques, previous algorithms used the better of a cluster-based rounding and a pivoting rounding.
Our most crucial ingredient to obtain the $4/3$ rounding guarantee is an interpolation between these roundings that runs the cluster-based one for a random number of steps before switching to the pivot-based one.
To go below $4/3$, we show that our rounding is in fact better than $4/3$, except for cases where almost all the LP cost comes from \pes{} with distances very close to $1/2$.
We then design the \emph{sign SDP}, with which we tackle exactly these cases.

\vspace{1cm}

\begin{quote}
\small
\noindent\textbf{Disclosure.}
We extensively used ChatGPT Astra 6.2 and 6.3 in the development of the algorithms and proofs presented in this paper, as well as in the preparation of the manuscript.
The interpolation between cluster-based and pivot rounding was suggested by Sina Azizeddin.
See the acknowledgements section for a more detailed discussion of our AI usage.

After obtaining the result, we worked on the write-up for 2 weeks (making sure we understand everything, giving proper attributions to previous work, simplifying it, and cleaning it).
We take full responsibility for the current write-up.

We note that part of the analysis is computer-assisted.
In particular, in the pivoting phase we need some functions that satisfy certain properties (any such functions suffice).
We use computer assistance to verify these properties for the particular functions we use in our paper\footnote{GitHub link for the computer-assisted part of the proof: \url{https://github.com/sinaazizeddin/cc-verification}}.

In the future, we will focus on removing the need for computer assistance and on further simplifying the exposition.
We commit to submitting a new version by the end of March 2027.
Everyone is welcome to write their own exposition as well.
\end{quote}

\end{abstract}

\thispagestyle{empty}
\newpage
\setcounter{tocdepth}{1}
\tableofcontents
\thispagestyle{empty}
\newpage
\setcounter{page}{1}

\section{Introduction}\label{sec:intro}

Clustering objects from pairwise similarity information is a basic task in data
analysis. A natural formulation is \CC{}~\cite{BBC04}, where we are given a
complete graph whose edges are labeled $+$ (similar) or $-$ (dissimilar).
The goal is to partition the nodes into clusters so as to minimize the number
of disagreements, namely \pes{} between clusters and \mes{} within clusters.
The number of clusters is not part of the input.

Correlation Clustering has found success in many applications, such as 
detecting duplicate database records~\cite{duplicate},
automated labelling~\cite{autoLabelAgrawal},
clustering ensembles~\cite{clusteringEnsembles},
identifying communities in networks~\cite{commDet,communityVeldt},
segmenting images~\cite{image2},
and
disambiguating names in web search~\cite{disambiguation},
among others.

Bansal, Blum, and Chawla~\cite{BBC04} introduced \CC{} and gave a constant-factor approximation.
Charikar, Guruswami, and Wirth~\cite{CGW05} gave a $4$-approximation by rounding the \emph{standard LP}. They also showed that the problem is APX-hard. Subsequently, Ailon, Charikar, and Newman~\cite{ACN08} introduced the \emph{pivoting} framework: pick a random node called the pivot, put it in a cluster together with its ``closeby'' nodes, remove the cluster, and repeat. Using this framework they gave a combinatorial $3$-approximation, and a $2.5$-approximation using the standard LP.
Chawla, Makarychev, Schramm, and Yaroslavtsev~\cite{CMSY15} improved the LP-based pivoting to a $2.06$-approximation. This nearly matches the best known lower bound of $2$ for the integrality gap of the standard LP.

Cohen-Addad, Lee, and Newman~\cite{CLN22} bypassed the barrier of $2$ using the Sherali--Adams hierarchy and correlated rounding, and obtained a
$(1.994+\eps)$-approximation.  Cohen-Addad, Lee, Li, and Newman~\cite{CLLN23}
combined pivoting with a new cluster-based approach, inspired by the Uniform Metric Labeling algorithm of Kleinberg and Tardos~\cite{KT02}, to obtain a $(1.73+\eps)$-approximation.
Cao, Cohen-Addad, Lee, Li, Newman, and Vogl~\cite{CCLLNV24,CCLLNV24arxiv} then introduced the \emph{cluster LP}, which has exponential size, and showed how to obtain a feasible solution of cost at most $(1+\eps)\opt$ in polynomial time, where $\opt$ denotes the cost of an optimal clustering.
As with the $(1.73+\varepsilon)$-approximation, they combined a cluster-based and a pivot-based rounding of the cluster LP into a $(1.485+\eps)$-approximation.
They also showed that the integrality gap of the cluster LP is at least $4/3$, and that \CC{} is hard to approximate within $24/23-\varepsilon$, unless $\mathrm{NP} \subseteq \mathrm{BPP}$.

In a recent preprint, Garc\'ia-Soriano and Schohn~\cite{GS26} improved the
approximation ratio to $1.3865+\eps$. Their rounding combines
cluster-based rounding with a continuous conditional pivot rule and uses a
variance charging argument in its analysis. They also gave an
approximation scheme for the fractional optimum of the cluster LP
through approximate dual separation.

These results place the integrality gap of the cluster LP between
$4/3$ and $1.3865$.
This raises two natural questions. \emph{Is the integrality gap of the cluster LP exactly $4/3$?} If so, \emph{can we approximate \CC{} with a better-than-$4/3$ factor?}

\paragraph{Our contribution.} We answer both questions in the affirmative. First, we round the cluster LP within a factor of $4/3$.
Second, we identify the tight cases of this analysis to be nearly half-integral, and handle them by adding a semidefinite relaxation of the edge signs. 
Taking the better of the cluster LP and the SDP roundings gives a $(4/3-10^{-63})$-approximation.

\subsection{Rounding the Cluster LP}
A \emph{fractional cover} assigns a weight $z_S\ge 0$ to every nonempty set $S\subseteq V$ such that $\sum_{S\ni u}z_S=1$ for every node $u$. Its \emph{distances} are $x_{uv}=1-\sum_{S\supseteq\{u,v\}}z_S$.
The cluster LP minimizes $\obj(x)=\sum_{uv\in E^+}x_{uv}+\sum_{uv\in E^-}(1-x_{uv})$ over all fractional covers.

\begin{align}
  &\min \sum_{uv\in E^+}x_{uv}
  +\sum_{uv\in E^-}(1-x_{uv}) \qquad\text{ s.t. }\\
  &\sum_{S\ni v}z_S=1
  &&\text{for every $v\in V$},\\
  &x_{uv}=1-\sum_{S\supseteq\{u,v\}}z_S
  &&\text{for every $uv\in\binom V2$},\\
  &z_S\ge0
  &&\text{for every nonempty $S\subseteq V$}.
\end{align}

This is a relaxation of \CC{}, as each clustering gives a fractional cover of the same cost, by taking its clusters with weight one.
Cao et al.~\cite{CCLLNV24,CCLLNV24arxiv} showed that the integrality gap of the cluster LP is at least $4/3$, and they rounded it within a factor of $1.485$.

In this work we give an algorithm rounding the cluster LP within a factor of $4/3$:

\begin{theorem}[Rounding the cluster LP]\label{thm:intro-cover}
There is a randomized algorithm that, given a fractional cover $z$ and distances $x$, returns a clustering $\cl$ with
\[
  \E[\obj(\cl)]\le\tfrac43\obj(x).
\]
Its expected running time is polynomial in the size of $z$.
\end{theorem}

Together with the lower bound of Cao et al.~\cite[Theorem~4]{CCLLNV24arxiv}, \cref{thm:intro-cover} gives:

\begin{corollary}[Integrality gap]\label{cor:gap}
The integrality gap of the cluster LP is exactly $4/3$.
\end{corollary}

In fact, we prove a stronger statement.
Our rounding saves a total of $10^{-4}\sum_e d_e(x_e)$, where $d_e$ is an explicit polynomial that vanishes only at a few \emph{critical distances}: $0$ and $1/2$ for a \pe{}, and $1$ for a \me{} (\cref{thm:cover}). We prove \cref{thm:intro-cover} and its stronger version in \cref{sec:cover}.

By \cref{cor:gap}, no rounding of the cluster LP alone can give a better-than-$4/3$ approximation factor.
We therefore introduce a new SDP relaxation and obtain the following:

\begin{theorem}[Approximation]\label{thm:main}
There exists a randomized algorithm that, given an instance of \CC{}, returns a clustering $\cl$ with
\[
  \E[\obj(\cl)]\le\left(\tfrac43-10^{-63}\right)\opt.
\]
Its expected running time is polynomial in $n$.
\end{theorem}

\subsection{Further related work}
\CC{} has also been studied on general weighted
graphs~\cite{weighted}, with hard pairwise
constraints~\cite{deterministicPivoting,EvangelosSTACS,kalavas,VeldtConstrained,AKV26}, and with
restrictions on cluster sizes~\cite{local}.
Other work considers dynamic~\cite{dynNik},
streaming~\cite{BehSingle,dynamicStream},
massively parallel~\cite{parallel,sub3parallel}, and differentially
private~\cite{differentialPrivacy} algorithms.
There are also sublinear-time
algorithms~\cite{sublinear,sublinearMikkel},
combinatorial approximation algorithms~\cite{combinatorialMikkel},
and parameterized algorithms~\cite{fpt}.

\section{Technical overview}\label{sec:overview}
We show that there exists a randomized algorithm that, given a
fractional cover $z$ with distances $x$, returns a clustering $\cl$
such that
\[
 \E[\obj(\cl)]\le\frac{4}{3}\obj(x)-10^{-4}D(x).
\]
The saving term $D(x)$ vanishes at the distances
appearing in the known $4/3$ integrality-gap
example~\cite[Theorem~4]{CCLLNV24arxiv}:
$1/2$ on \pes{}, and $1$ on \mes{}.
We then combine this additional saving with the sign SDP rounding
to obtain an approximation ratio strictly below $4/3$.

\subsection{$4/3$-Approximation - Rounding the Cluster LP}

Earlier algorithms combine cluster-based and pivot-based rounding by
running them separately and returning the better clustering.
We use an interpolation between these two roundings: we first perform a partial cluster-based rounding, then complete
the clustering by pivot-based rounding on the remaining nodes.
The main issue is to make the guarantees of these two phases
fit together. Before each pivot iteration, we modify the remaining fractional
cover through \emph{improving node moves}. These moves establish
the additional inequalities needed for the analysis.

\paragraph{Partial cluster-based rounding}
We begin with the usual cluster-based rounding procedure.
Each step samples a set with probability proportional to its
weight and clusters its remaining nodes.
However, we stop after a random number of steps.
Writing $Z=\sum_S z_S$, we sample
$N\sim\operatorname{Poisson}(\lambda Z)$ for a fixed constant
$\lambda$, and perform $N$ steps.

The Poisson stopping rule makes the remaining cover easy to
analyze. An edge $e=uv$ survives precisely when none of the
sampled sets contains either endpoint.
The total weight of sets containing at least one endpoint is
$1+x_e$, so its survival probability is $Q(x_e)=e^{-\lambda(1+x_e)}$.
Notice that if we sampled $N$ uniformly at random, then $Q(x_e)$ would also depend on $Z$, preventing us from expressing the survival probability solely in terms of the distance of the edge.

If the edge is decided during this phase, its expected cost
is the same as in the complete cluster-based rounding:
\[
 c_e=
 \begin{cases}
 \frac{2x_e}{1+x_e},&e\in E^+,\\[2pt]
 \frac{1-x_e}{1+x_e},&e\in E^-.
 \end{cases}
\]
Indeed, the first sampled set containing an endpoint determines
whether the endpoints are joined or separated.

What guarantee should the second phase provide?
We assign each edge a budget $b_e=b^{\sigma_e}(x_e)$ (where $\sigma_e$ is the sign of the edge) and define
\[
 \Phi(W,z)=\sum_{e\in\binom W2}b_e.
\]
Our goal is for the pivot-based phase to complete the clustering
with expected cost at most $\Phi(W,z)$.
Thus the first phase must pay for its own cost together with
the budget it leaves behind.
Let $\mathcal P$ be the partial clustering and $W$ the remaining
node set. 
We choose $\lambda$ and the budget functions so that
\[
 \E[\cost(\mathcal P)+\Phi(W,z^W)]
 \le \frac{4}{3}\obj(x)-10^{-4}D(x),
\]
where $z^W$ is the restriction of $z$ on $W$.

The role of the first phase is therefore to guarantee the survival probabilities that determine the budgets available to the pivot-based phase.

\paragraph{Pivot-based rounding}
We follow the standard pivot rounding approach~\cite{ACN08}.
As in the earlier Cluster LP roundings~\cite{CCLLNV24arxiv,GS26},
we choose a uniform pivot $w$, sample a set $S\ni w$ with probability
$z_S$, and form a cluster around $w$.

The new ingredient is that our decisions on positive neighbors
are correlated even after conditioning on $w$ and $S$.
We draw one uniform threshold $U\in[0,1]$ for all these neighbors.
If $u\in S$, we include $u$ when
$1-U<p^+_{\mathrm{in}}(x_{wu})$.
Otherwise, we include it when
$U<p^+_{\mathrm{out}}(x_{wu})$.

For a negative neighbor, if $u\in S$, we always include it.
Otherwise, we include it with probability $p^-(x_{wu})$,
independently of the other negative neighbors and of $U$.

\paragraph{Node moves}
The remaining fractional cover need not be suitable for this
pivot rule. In particular, a pivot may cost more in expectation
than the budget it releases. These deficits appear in the
standard triangle-based analysis, which we also follow. 
Before choosing the pivot,
we therefore update our fractional cover, in order to save budget and establish
additional inequalities needed for the triangle-based analysis.

A \emph{node move} $(u,A,B,\delta)$, where $u\in A\setminus B$ and
$\delta$ is a small amount of available weight, performs the
following updates simultaneously:
\[
 \begin{aligned}
 z_A&\gets z_A-\delta,
 &z_{A\setminus\{u\}}&\gets z_{A\setminus\{u\}}+\delta,\\
 z_B&\gets z_B-\delta,
 &z_{B\cup\{u\}}&\gets z_{B\cup\{u\}}+\delta.
 \end{aligned}
\]
Every node still has total covering weight one, and only
distances incident to $u$ change.
To see which moves are useful, give each set the score
\[
 L_u(S)=\sum_{v\in S\setminus\{u\}}b'_{uv},
 \qquad
 b'_{uv}=(b^{\sigma_{uv}})'(x_{uv}).
\]
Recall that the budget is
$\Phi(W,z)=\sum_{e\in\binom W2}b_e$.
By keeping $\delta$ small, the decrease in this budget is close
to $\delta(L_u(B)-L_u(A))$.
We formalize this through defining the \emph{gain} of a move, which accounts for the error and lower-bounds the actual budget decrease.

Several moves of the same node may together provide enough gain
even when none does alone. We therefore also consider sequences
with a small total transfer. Let $R$, initially zero, record the
accumulated gains in the current pivot iteration. We call a node
sequence \emph{improving} if its gain exceeds a prescribed fraction
of $R$. We repeatedly look for a node admitting such a sequence,
apply it, add its gain to $R$, and recompute the scores, until
no node admits one. Only then do we choose the pivot and construct its cluster
using the pivot rule described above.

Recall that the gain of a move is almost
$\delta(L_u(B)-L_u(A))$. Therefore, we prefer to take membership weights from sets of low score ($A$)
and send them to sets of high score ($B$).
We use this observation to find improving node sequences
greedily.

\paragraph{Triangle-based analysis with charging}
As in the usual pivot analysis~\cite{ACN08}, we also use a standard
triangle-based analysis. The difference here is that we have
altered the fractional solution and are therefore working with
a new budget, while the desired guarantee concerns the original
budget at the start of the iteration.
This is precisely where the accumulated gain $R$ helps, since
it lower-bounds the budget decrease caused by the node moves.
It therefore suffices to prove
$$\sum_T(\Delta(T)-\cost(T))\ge-mR,$$ 
where $m=|W|$, the sum includes ordinary and degenerate triangles, and
$\Delta(T)$ and $\cost(T)$ sum the corresponding contributions
over the possible pivots of $T$.
Requiring $\cost(T) \le \Delta(T)$ for every triangle would be
too restrictive. Instead, similarly to~\cite{CLN22}, we construct a charging function $h(T)$
with $\sum_T h(T)\ge-mR$ and prove
$\cost(T)+h(T)\le\Delta(T)$ for every triangle.
We take 
$$h(T)=h_{\mathrm{move}}(T)+h_{\mathrm{var}}(T).$$
The construction of $h_{\mathrm{var}}$ follows the variance
charging approach of García-Soriano and Schohn~\cite{GS26}:
expanding variances into triangle contributions gives a charge
with nonnegative total. We include an additional variance to
account for the correlations introduced by the shared threshold
$U$.
The construction of $h_{\mathrm{move}}$ uses the fact that no
improving node sequence remains in the current fractional cover.
This gives comparison inequalities that, when grouped by
triangles, yield 
$$\sum_T h_{\mathrm{move}}(T)\ge-mR.$$
Together, these establish the required total-charge bound,
leaving the local inequalities ($\cost(T)+h(T)\le\Delta(T)$), which we verify with computer
assistance.

\subsection{Beyond \texorpdfstring{$4/3$}{4/3}-Approximation - Rounding the Sign SDP}\label{sec:ov-tight}
The factor $4/3$ of our rounding is tight only on certain nearly half-integral LP solutions, and in particular when the LP cost is almost entirely coming from \pes{} at distance very close to $1/2$.
For ease of exposition, let us then assume that $x_{uv} \in \{0,1/2,1\}$ and that an edge $uv$ is a \me{} iff $x_{uv} = 1$.
We call a \pe{} $uv$ with $x_{uv} = 0$ \emph{short}, a \pe{} $uv$ with $x_{uv} = 1/2$ \emph{middle}, and a \me{} $uv$ with $x_{uv} = 1$ \emph{far}.

Our goal is to find a new relaxation and a rounding that performs well on exactly these instances.

\paragraph{The sign SDP}\label{sec:ov-sign}
As noted in~\cite{CCLLNV24arxiv}, their hard instances that give rise to the $4/3$ lower bound on the integrality gap of the cluster LP are ``based on the fact that the LPs generally cannot distinguish nearly bipartite graphs and random graphs.''
They note, however, that ``other polynomial-time algorithms (e.g., SDPs) can distinguish between them!''
We therefore proceed to design an SDP that we call the \emph{sign SDP}.

In an integral clustering (meaning $x_e\in \{0,1\}$), give each edge $e$ the sign $s_e=1-2x_e\in\{\pm1\}$, so $s_e=+1$ if and only if the endpoints of $e$ are joined. Consider a triangle $T$ with edges $e,f,g$, where $e$ and $f$ share a node. Then $s_es_f=-1$ if and only if exactly one of $e$ and $f$ is cut. This happens if and only if $g$ is cut and $T$ intersects exactly two clusters. Writing $x_T\in\{0,1\}$ for the indicator that $T$ intersects three clusters, it is straightforward to verify that:
\[
  \frac{1-s_es_f}2=x_g-x_T,\qquad 0\le x_T\le x_e+x_f-x_g.
\]
The \emph{sign SDP} relaxes the signs $s_e$ to unit vectors $\sv_e$ and the variables $x_e,x_T$ to be fractional values in $[0,1]$, subject to these constraints. With $\|\sv_e-\sv_f\|^2=2-2\langle\sv_e,\sv_f\rangle=4(x_g-x_T)$, the geometry of a triangle with two middle edges $e$ and $f$ is as follows.
\begin{itemize}
  \item If $g$ is short, then $x_g=0$. As $4(x_g-x_T)\ge 0$ we get $x_T=0$, and so $\sv_e= \sv_f$.
  \item If $g$ is far, then $x_g=1$. As  $x_T\le x_e+x_f-x_g = 0$, we get $x_T=0$, and so $\sv_e=-\sv_f$.
  \item If $g$ is middle, then the three vectors of $T$ are equidistant, and the angle between any two of them is at most $90^\circ$ (because all three inner products are equal to $2x_T\ge 0$).
\end{itemize}

Interestingly, we can already see why the sign SDP rules out the fractional solution that establishes the integrality-gap lower bound of~\cite{CCLLNV24arxiv}.
Their instance is the line graph of a complete graph, where all \pes{} are middle and all \mes{} are far.
It is straightforward to verify that these instances contain induced cycles of length five in the graph of
\pes{}.
Let $e_1,\ldots,e_5$ be consecutive edges of such a cycle.
Since all diagonals are far, consecutive sign vectors must
be antipodal, giving
\[
  \sv_{e_1}=-\sv_{e_2}=\sv_{e_3}=-\sv_{e_4}
  =\sv_{e_5}=-\sv_{e_1},
\]
a contradiction.

\paragraph{Hyperplane rounding}
We say that a triangle $T = \{a,b,c\}$ is a violation if it contains exactly $2$ \pes{} ($++-$ triangle). 
Notice that if there exists no violation, then we can obtain a zero cost clustering by putting all \pes{} together.
Here we show how to modify (few) signs and eliminate most of the violations, which is enough for our purposes.
It is then well understood how to obtain a clustering with small cost, using e.g. the popular \textsc{Pivot}~algorithm~\cite{ACN08}.

We first show that a standard hyperplane rounding nearly gives us this result.
We sample a random Gaussian vector $\gv$ and give each middle edge the sign $\sigma_e=\sgn\langle\gv,\sv_e\rangle$. Short edges maintain the sign $+1$, and far edges maintain the sign $-1$. Each middle edge changes its sign with probability $1/2$. A middle edge costs $1/2$ in the LP, so the expected number of changed signs is $\obj(x)$ in total.

This gives us a good cost guarantee and eliminates most types of violations: for a triangle $T=\{u,v,w\}$ 
\begin{itemize}
    \item if $T$ contains at least one short edge $uv$, then the other two edges $uw,vw$ are of the same type by triangle inequality. If they are both short ($+++$ triangle) or both far ($+--$), then we have no violation. If they are both middle, then we already proved that $\sv_{uw} = \sv_{vw}$, and thus they receive the same sign from the hyperplane rounding ($+++$ or $+--$), meaning there will not be any violation,
    \item else, if $T$ contains at least one far edge $uv$, then either it contains at least two far edges ($+--$ or $---$) or $uw,vw$ are both middle edges. In the latter case, we already proved that $\sv_{uw} = -\sv_{vw}$, and thus they receive opposite signs ($+--$). Again, there is no violation,
    \item else, we have three middle edges. We already proved that in this case the respective vectors are equidistant. If this distance is small, then all pairwise angles are small, and the rounding is unlikely to give them different signs. However, we have no guarantee if their distance is not small. For instance, if the three sign vectors are pairwise orthogonal, then their signs are independent, and the triangle is a violation with probability $3/8$.
\end{itemize}

From the above discussion, the main problem is \emph{wide} triangles, that is triangles with three equidistant middle edges of not too small pairwise distance.

\paragraph{Fixing wide triangles}
We fix the problem with wide triangles by slightly modifying our signing $\sigma$ to obtain a new signing $H$.
For convenience, we set $\sigma_{uu}=+1$ for every node $u$.
We associate each node $u$ with a \emph{reference} node $r(u)$, and set $H_{uv} = \sigma_{ur(u)}\sigma_{vr(v)}$ when $uv$ is a middle edge with $r(u)=r(v)$.
For all other edges $e$ we maintain the previous signing, that is $H_e = \sigma_e$.
Importantly, the references are chosen independently of the sampled random Gaussian vector $\gv$.

To see how this helps, assume a wide triangle $T$ has all its three nodes $u,v,w$ agree on the same reference $z=r(u)=r(v)=r(w)$.
Then we have $H_{uv}H_{uw}H_{vw} = \sigma_{uz}^2\sigma_{vz}^2\sigma_{wz}^2 = 1$, and thus there is no violation.

Regarding the new cost, it suffices to show that the sign of a middle edge $uv$ for which we invoke the new mechanism is negative with probability at most $1/2$.
We only invoke the new mechanism when $u,v$ have a common reference $r$.
If neither $ur$ nor $vr$ is middle, then by triangle inequality both must be far, and so $\sigma_{ur}\sigma_{vr} = 1$.
If exactly one of them is middle (say $ur$), $\sigma_{ur}$ is negative with probability $1/2$ while $\sigma_{vr}$ is deterministic, meaning that $H_{uv}$ is negative with probability $1/2$.
Finally, if both are middle then we already proved that the angle between them is at most $90^\circ$, and thus the hyperplane rounding separates them with probability at most $1/2$.

It is easy to see that triangles with at most one middle edge are not violations, no matter how we pick the references, exactly as in the case of hyperplane rounding.
Similarly if we have a short edge $uv$ and two middle edges $uw,vw$: assuming the 3 corners have the same reference $z$, it holds that $H_{uv}H_{uw}H_{vw} = H_{uw}H_{vw} = \sigma_{uz}\sigma_{zw}\sigma_{vz}\sigma_{zw} = \sigma_{uz}\sigma_{vz}$. 
Here we use that $uv$ being short forces $uz,vz$ to be of the same type: in the interesting case where both are middle, we have $\sv_{uz} = \sv_{vz}$ and thus $\sigma_{uz} = \sigma_{vz}$.

The only problem is when $uv$ is far and $uw,vw$ are middle. Using a similar analysis, it suffices to prove that $\sigma_{uz} \ne \sigma_{vz}$. This is in general not correct (e.g. if both $uz,vz$ are far). Rather, we show that it holds under a particular rule for selecting references.

What therefore remains is to present a reference selection procedure that satisfies:
\begin{itemize}
	\item if $uv$ is a far edge with $z=r(u)=r(v)$, then $\sigma_{uz} \ne \sigma_{vz}$, and 
	\item for each triangle $T=\{u,v,w\}$ with at least two middle edges we have $z=r(u)=r(v)=r(w)$.
\end{itemize}

\paragraph{Reference selection}
We now show that wide triangles can in fact help us with the reference selection.
Let $T=\{a,b,c\}$ be a wide triangle, and $S_T$ be the set of nodes with a middle edge towards $T$.
Through a straightforward (but tedious) case analysis, one can show:
\begin{enumerate}[label=\textup{(\roman*)}]
    \item \emph{if $u\in S_T$ (say $ua$ is middle), then $u$ has at least two middle edges towards $T$}:
    If one of $ub,uc$ is short, then the other is middle by triangle inequality.
    Otherwise, suppose for a contradiction that both $ub$ and $uc$ are far.
    Intuitively, $ua$ being middle means that $u$ takes one half of $a$'s covering.
    But $ub$ and $uc$ being far means that both $b$ and $c$ take the other half of $a$'s covering.
    This would imply $\sv_{ab} = \sv_{ac}$, contradicting that $T$ is wide.
    \item \emph{if $u\in S_T$ and $uv$ is a middle edge, then $v$ is also in $S_T$}:
    Suppose $v\notin S_T$, so $v$ is far from all three corners (otherwise triangle inequality is violated). Since $uv$ is middle, $v$ occupies half of $u$. Thus the at least two corners joined to $u$ by a middle edge (say $ua,ub$) must occupy exactly the other half.
    Thus all middle edges from $u$ towards $T$ have the same sign vector. If $uc$ is also middle, equidistance implies that all three sign vectors of $T$ coincide. Otherwise, $\sv_{ac}=\sv_{bc}$, since both are equal to $\sv_{ua}$ if $uc$ is short, or to $-\sv_{ua}$ if $uc$ is far. Either case contradicts wideness.
    \item \emph{if $uv$ is far and $u,v\in S_T$, then for each node $z\in T$ either $uz,vz$ are middle, or one is far and the other is short}.
    What is important here is that if both $u$ and $v$ have $z$ as a reference, then indeed we get $\sigma_{uz}\ne \sigma_{vz}$ as required.
    Up to symmetry, point~\textup{(i)} and the triangle inequality reduce the interesting cases to $u$ having one far and two middle edges, while $v$ has no short edges; arguments similar to the ones used for \textup{(i)} rule out this configuration.
\end{enumerate}

These suggest the following reference selection.
By \textup{(ii)}, $S_T$ is precisely the connected component
of the graph of middle edges containing $T$.
If a connected component of the middle edges graph contains a wide triangle $T=\{a,b,c\}$, give all the nodes in this component the same reference $a$ (if no wide triangle exists, standard hyperplane rounding suffices).
Within each component containing a wide triangle, we then have:
\begin{itemize}
	\item if $uv$ is a far edge with $z=r(u)=r(v)$, then $\sigma_{uz} \ne \sigma_{vz}$, directly from \textup{(iii)}, and 
	\item for each triangle $T=\{u,v,w\}$ with at least two middle edges (say $uv$ and $uw$) we have $r(u)=r(v)=r(w)$ since all nodes belong to the same connected component.
\end{itemize}

We briefly note what happens when bad edges exist, that is,
edges that are neither short, middle, nor far.
We now exclude from $S_T$ any node with a bad edge towards $T$.
Most of the arguments carry through, with the most notable
exception that if $u\in S_T$ and $uv$ is a middle edge,
then $v$ is not necessarily in $S_T$.
This may require us to use multiple wide triangles per
connected component to select references.
However, whenever this happens, we can prove that $v$ has a bad edge
towards $T$.
We exploit this property by charging the additional cost to bad edges.
This is fine because our algorithm can afford to pay any
constant times the number of bad edges.

\subsection{Organization}

\Cref{sec:prelim} fixes notation.
\Cref{sec:cover} proves \cref{thm:intro-cover} and its stronger
version, \cref{thm:cover}.
\Cref{sec:below} introduces the sign SDP and proves
\cref{thm:main}, assuming the SDP rounding guarantee established
in \cref{sec:sdp-rounding}.
\Cref{app:verification} contains deferred proofs for
\cref{sec:cover}.
\Cref{app:triangle-weights} specifies the charging parameters
and describes the computer-assisted verification of the local
inequalities.
\Cref{app:solvingTheClusterLP} shows how to simultaneously solve the sign SDP and the cluster LP.

\section{Preliminaries}\label{sec:prelim}

Let $V$ be the set of $n$ nodes, and let
$\binom V2=E^+\uplus E^-$. We write $uv$ for the unordered pair
$\{u,v\}$ and $\sigma_e\in\{+,-\}$ for the input sign of an edge $e$.
For a clustering $\cl$, let $\obj(\cl)$ be its number of
disagreements, and let $\opt=\min_{\cl}\obj(\cl)$.

\paragraph{Fractional covers.}
A fractional cover assigns weights $z_S\ge0$ to nonempty sets
$S\subseteq V$ such that $\sum_{S\ni u}z_S=1$ for every node $u$.
Its support consists of the sets of positive weight.
For distinct nodes $u,v,w$, write
\[
 y_{uv}=\sum_{S\supseteq\{u,v\}}z_S,\qquad
 x_{uv}=1-y_{uv},\qquad
 y_{uvw}=\sum_{S\supseteq\{u,v,w\}}z_S.
\]
We call $x_{uv}$ the distance of $uv$ and $y_{uvw}$ the triple
mass of $T=\{u,v,w\}$, also denoted by $y_T$.
An explicit cover is given by its support sets and their weights.

To restrict $z$ to $W\subseteq V$, replace each support set $S$
by $S\cap W$, discard empty sets, and combine equal sets.
The resulting cover $z^W$ has weights
\[
 z^W_A=\sum_{S:\,S\cap W=A}z_S
 \qquad(\varnothing\ne A\subseteq W).
\]
For a fixed node $w$, the weights of sets containing $w$ sum to
one. Sampling such a set $S$ with probability $z_S$ gives
\[
\Pr[u\in S]=y_{wu},\qquad
 \Pr[u,v\in S]=y_{uvw}
 \qquad(u,v\ne w,\ u\ne v).
\]

\begin{lemma}[Fractional covers]\label[lemma]{lem:covers}
Every fractional cover satisfies the following.
\begin{enumerate}[label=(\roman*)]
 \item Sets containing exactly one endpoint of $uv$ have total
 weight $2x_{uv}$, and sets containing at least one endpoint have
 total weight $1+x_{uv}$.
 \item The distances satisfy the triangle inequalities.
 \item For a triangle $T$ and every ordering $e,f,g$ of its edges,
 $\max\{0,1-x_f-x_g\}\le y_T\le1-x_e$.
 \item Restriction to $W$ preserves feasibility and all distances
 and triple masses on $W$.
\end{enumerate}
\end{lemma}
\begin{proof}
Each endpoint of $uv$ has covering weight one, and their common
weight is $1-x_{uv}$, proving (i).
Sets containing $u$ but not $w$ either omit $v$ or contain $v$
but not $w$, so $x_{uw}\le x_{uv}+x_{vw}$.
For (iii), among the sets containing the common endpoint of
$f,g$, the other two nodes occur together with weight at least
$\max\{0,(1-x_f)+(1-x_g)-1\}$ and at most $1-x_e$.
Finally, restriction preserves every membership within $W$,
proving (iv).
\end{proof}

\paragraph{Edge costs and the saving term.}
For each sign, define
\[
 \begin{aligned}
 \ell^+(x)&=x,
 \qquad&\ell^-(x)&=1-x,\\
 d^+(x)&=x\left(x-\frac{1}{2}\right)^2,
 \qquad&d^-(x)&=1-x.
 \end{aligned}
\]
Write $\ell_e=\ell^{\sigma_e}$ and $d_e=d^{\sigma_e}$, so that
\[
 \obj(x)=\sum_e\ell_e(x_e),\qquad
 D(x)=\sum_e d_e(x_e).
\]
The summands of $D(x)$ vanish exactly at the critical distances:
$0$ and $1/2$ on \pes{}, and $1$ on \mes{}.
For $\theta\in(0,1/4]$, call an edge \emph{$\theta$-bad} if
its distance is more than $\theta$ from every critical distance
of its sign, and let $B_\theta(x)$ be the number of such edges.
Each $\theta$-bad edge contributes more than $\theta^3$ to
$D(x)$, hence
\begin{equation}\label{eq:bad-discount}
 D(x)\ge\theta^3 B_\theta(x).
\end{equation}

\paragraph{Budget functions.}
Write $t_+=\max\{t,0\}$. The rounding in \cref{sec:cover} uses
\begin{equation}\label{bud}
 \begin{aligned}
 b^+(x)&=
 \begin{cases}
 b_0(x),&0\le x\le\frac{5}{6},\\
 b_0(\frac{5}{6})+\frac{72}{25}(x-\frac{5}{6}),
     &\frac{5}{6}<x\le1,
 \end{cases}\\
 b^-(x)&=(1-x)\left[
 3\left(\frac{3x+7}{10}\right)^2
 -\left(\frac{(13x-12)_+}{4}\right)^2
 \right],
 \end{aligned}
\end{equation}
where
\[
 b_0(x)=x\left(\frac{4}{3}
 +\frac{8}{7}\left(x-\frac{1}{2}\right)
 +\frac{8}{25}\left(x-\frac{1}{2}\right)^2\right).
\]
The following properties are used in the analysis of node moves.
Their proof is given in \cref{app:derivatives}.

\begin{lemma}[Properties of the budget functions]
\label[lemma]{lem:budgets}
The functions $b^+$ and $b^-$ are continuously differentiable
on $[0,1]$. For $\sigma\in\{+,-\}$ and $x,x'\in[0,1]$,
\begin{enumerate}[label=(\roman*)]
 \item $0\le b^\sigma(x)\le2$.
 \item $\frac{3}{4}<(b^+)'(x)<3$ and $-3<(b^-)'(x)<0$.
 \item $\left|(b^\sigma)'(x)-(b^\sigma)'(x')\right|
 \le6|x-x'|$.
\end{enumerate}
\end{lemma}

\section{Rounding the Cluster LP}\label{sec:cover}

In this section we prove the following theorem, which is the stronger version of \cref{thm:intro-cover}.

\begin{theorem}[Rounding the cluster LP]\label{thm:cover}
Given an explicit fractional cover $z$ with distances $x$, \cref{alg:cover} returns a clustering $\cl$ in expected
polynomial time such that
$$
\E[\obj(\cl)]\le\frac43\obj(x)-10^{-4}D(x).
$$
\end{theorem}
Without the final term, this inequality already gives a
$4/3$-approximation with respect to the cluster LP. The additional
saving lets us go beyond $4/3$.
In \cref{sec:below,sec:sdp-rounding} we combine this guarantee with
a rounding of the sign SDP to obtain an approximation ratio
strictly below $4/3$.

Cao et al.~\cite[Theorem~4]{CCLLNV24arxiv} showed that the
integrality gap of the cluster LP is at least $4/3$.
Thus a uniform improvement on this factor is impossible.
Their gap construction pays only for \pes{} at distance $1/2$ (note that \pes{} at distance $0$ and \mes{} at distance $1$ are the only cases where no cost is incurred).
This motivates the definition of $D(x)$, whose summands vanish exactly at these distances.

\subsection{The Algorithm}\label{sec:cover-algorithm}

Our algorithm has two phases. We begin with a partial cluster-based
rounding procedure that runs for a random number $N$ of steps.
This produces a partial clustering $\mathcal P$ and leaves a set $W$
of unclustered nodes. We then restrict the fractional cover $z$
to $W$ and continue with pivot-based rounding until all nodes
are clustered.

Before each iteration of the pivot-based phase, we apply local
operations to the current fractional cover $z$, which we call
\emph{improving node moves}. These operations preserve feasibility
and establish additional properties needed for the analysis of the
next pivot. We then perform one pivot iteration, output its cluster,
and repeat on the remaining nodes.

\paragraph{Partial Cluster-Based Rounding}

Let $Z=\sum_S z_S$ and $\lambda=\frac23\log\frac{16}{7}$.
We sample the number of steps
\[
 N\sim\operatorname{Poisson}(\lambda Z).
\]
We then run the usual cluster-based rounding algorithm for $N$ steps.
Each step independently samples a set $S$ with probability $z_S/Z$
and forms a cluster from its remaining nodes, if any.

This produces a partial clustering $\mathcal P$ and a set $W$ of
unclustered nodes. A node belongs to $W$ precisely when none
of the sampled sets contains it. We pass $W$ and the restricted
cover $z^W$ to the pivot-based phase.

\begin{algorithm}[htbp]
 \caption{Rounding the cluster LP}\label{alg:cover}
 \begin{algorithmic}[1]
  \Require A complete signed graph on $V$ and a fractional cover $z$.
  \State $W\gets V$, \quad $\mathcal P\gets\varnothing$.
  \State $Z\gets\sum_S z_S$, \quad
         $\lambda\gets\frac23\log\frac{16}{7}$.
  \State Draw $N\sim\operatorname{Poisson}(\lambda Z)$.
         \label{line:prefix}
  \For{$i=1,\ldots,N$}
   \State Independently sample $S$ with probability $z_S/Z$.
   \State $C\gets S\cap W$.
   \If{$C\ne\varnothing$}
    \State $\mathcal P\gets\mathcal P\cup\{C\}$,
           \quad $W\gets W\setminus C$.
   \EndIf
  \EndFor
  \State Restrict $z$ to $W$ and run \cref{alg:pivot}
         on $(W,z^W)$ to obtain $\cl_W$.
  \State \Return $\mathcal P\cup\cl_W$.
 \end{algorithmic}
\end{algorithm}

Since the description of \cref{alg:pivot} requires a few more
definitions, we first analyze the partial clustering produced by
\cref{alg:cover} and determine the budget for the remaining nodes.

\subsection{Cost and Remaining Budget}
\label{sec:clocks}

When we output a cluster $C$ from the current set $W$, we decide
every edge meeting $C$. Write $\cost_W(C)$ for the number of
\pes{} from $C$ to $W\setminus C$ plus the number of \mes{} inside $C$, and
$\cost(\mathcal P)$ for the total cost decided by the partial
clustering $\mathcal P$. In particular, $\cost(\mathcal P)$ includes
the \pes{} from its clusters to the remaining nodes.

Following Cao et al.~\cite[Section~2.2]{CCLLNV24arxiv}, we assign
each undecided edge $e$ a budget $b_e=b^{\sigma_e}(x_e)$.
We write $\Phi(W,z)$ for the total budget and $\Delta_W(C)$ for
the budget released when we output $C$. Thus
\begin{equation}\label{eq:phi}
 \Phi(W,z)=\sum_{e\in\binom W2}b_e,\qquad
 \Delta_W(C)=\sum_{\substack{e\in\binom W2\\ e\cap C\ne\varnothing}} b_e
 =\Phi(W,z)-\Phi(W\setminus C,z^{W\setminus C}).
\end{equation}
The last equality holds because restriction preserves the distances
of the remaining edges. 

\begin{lemma}[Partial cluster-based rounding]\label[lemma]{lem:prefix}
The partial clustering $\mathcal P$ and the remaining set $W$ in
\cref{alg:cover} satisfy
$$
 \E[\cost(\mathcal P)+\Phi(W,z^W)]
 \le \frac{4}{3}\obj(x)-10^{-4}D(x).
$$
\end{lemma}
\begin{proof}
Fix an edge at distance $x$. Sets meeting at least one endpoint
have total weight $1+x$. Since $N\sim\operatorname{Poisson}(\lambda Z)$,
the probability that neither endpoint is clustered is
\[
 Q(x)=\E\left[\left(1-\frac{1+x}{Z}\right)^N\right]
      =e^{-\lambda(1+x)}.
\]
Conditional on the edge being decided, each set $S$ meeting it has
probability $\frac{z_S}{1+x}$ of being the first such set sampled.
By \cref{lem:covers}~(i), sets containing exactly one endpoint have total weight $2x$, and
those containing both have weight $1-x$.
The conditional costs are therefore
\[
 c^+(x)=\frac{2x}{1+x},\qquad c^-(x)=\frac{1-x}{1+x}.
\]
If the edge survives, it retains its budget. It suffices to show
for each sign $\sigma$ that
\begin{equation}\label{prefneed}
 \frac{4}{3}\ell^\sigma(x)-(1-Q(x))c^\sigma(x)-Q(x)b^\sigma(x)
 \ge 10^{-4}d^\sigma(x).
\end{equation}
We prove the two cases in \cref{app:prefix}.
\begin{claim}[Positive edges]\label[claim]{clm:prefix-plus}
For every $x\in[0,1]$,
\[
 (1-Q(x))\frac{2x}{1+x}+Q(x)b^+(x)
 \le \frac{4}{3}x-10^{-4}x\left(x-\frac{1}{2}\right)^2 .
\]
\end{claim}
\begin{claim}[Negative edges]\label[claim]{clm:prefix-minus}
For every $x\in[0,1]$,
\[
 (1-Q(x))\frac{1-x}{1+x}+Q(x)b^-(x)
 \le \left(\frac{4}{3}-10^{-4}\right)(1-x).
\]
\end{claim}
Summing \eqref{prefneed} over the edges proves the lemma.
\end{proof}

Since $\obj(\cl)=\cost(\mathcal P)+\obj(\cl_W)$, it now suffices to
prove that the clustering $\cl_W$ returned by \cref{alg:pivot} satisfies
\begin{equation}\label{eq:pivot-goal}
 \E[\obj(\cl_W)\mid W,z^W]\le\Phi(W,z^W).
\end{equation}

\subsection{Node Moves}\label{sec:pivot-transfers}

In this section, we define \emph{node moves}, specify when a
node move is \emph{improving}, and describe how we use these
moves in our algorithm.

Fix an iteration of the pivot-based phase. Let $W$ be the set of
remaining nodes, $z$ be the current fractional cover, and
$m=|W|$. Before forming the cluster in this iteration, we perform
node moves that update $z$ while $W$ remains fixed.

\begin{definition}[Node move]\label[definition]{def:node-move}
A \emph{node move} $(u,A,B,\delta)$ transfers $\delta$ units of
the membership of $u$ from $A$ to $B$, where $A,B\subseteq W$,
$u\in A\setminus B$, and $0<\delta\le\min\left\{z_A,z_B,\frac{1}{6m}\right\}$.
It performs the following updates simultaneously.
\[
 \begin{aligned}
 z_A&\gets z_A-\delta,
 & z_{A\setminus\{u\}}&\gets z_{A\setminus\{u\}}+\delta,\\
 z_B&\gets z_B-\delta,
 & z_{B\cup\{u\}}&\gets z_{B\cup\{u\}}+\delta.
 \end{aligned}
\]
If $A=\{u\}$ or $B=\varnothing$, ignore updates to
$z_{\varnothing}$. When $B=\varnothing$, also omit $z_B$ from
the minimum.
\end{definition}
By definition, in a node move with $A=B\cup\{u\}$, the updates cancel and the
fractional cover remains unchanged.

A node move $(u,A,B,\delta)$ shortens the distances from $u$
to $B\setminus A$ by $\delta$ and lengthens those from $u$ to
$A\setminus(B\cup\{u\})$ by $\delta$. All other distances remain
unchanged, as we show in the following lemma.

\begin{lemma}[Effect of a node move]\label[lemma]{lem:move-effect}
Applying a node move $(u,A,B,\delta)$ to a fractional cover $z$
gives a fractional cover $z'$. The distances satisfy
$$
 x'_{uv}-x_{uv}
 =\delta\big(\1[v\in A]-\1[v\in B]\big)
 \qquad(v\ne u),
$$
and $x'_e=x_e$ for every edge $e$ not incident to $u$.
\end{lemma}
\begin{proof}
The bound on $\delta$ ensures that all weights remain nonnegative.
The move removes and restores $\delta$ units of the membership
of $u$, including when $B=\varnothing$. Every other node keeps
the same total membership, so $z'$ is a fractional cover.

The total weight of sets containing both $u$ and $v$ changes by
$\delta(\1[v\in B]-\1[v\in A])$, and the weight covering both endpoints of
any edge not incident to $u$ remains unchanged, proving the lemma.
\end{proof}

For each set $S\subseteq W$, define
\[
 L_u(S)=\sum_{v\in S\setminus\{u\}}b'_{uv},
 \qquad b'_e=(b^{\sigma_e})'(x_e).
\]
Consider a node move $M=(u,A,B,\delta)$ and let $z'$ be the
resulting cover. By \cref{lem:move-effect} and \cref{lem:budgets}~(iii), Taylor's inequality gives
\begin{equation}\label{eq:taylor-single}
 \Phi(W,z)-\Phi(W,z')
 \ge \delta\big(L_u(B)-L_u(A)\big)-3(m-1)\delta^2.
\end{equation}
Since $\delta\le\frac{1}{6m}$, the last term is at most
$\frac{\delta}{2}$. We therefore define the \emph{gain} of $M$ by
\begin{equation}\label{eq:move-gain}
 g(M)=\delta\left(L_u(B)-L_u(A)-\frac{1}{2}\right).
\end{equation}
Thus, $g(M)$ is a lower bound on the decrease in the total budget
$\Phi$ caused by the move.

Let $R$, initialized to zero at the start of the current
iteration, record the accumulated gain. For an individual node
move $M$, we would update $R\gets R+g(M)$. Our algorithm uses a slightly
modified update rule, which we describe below.

\begin{definition}[Improving node move]\label[definition]{def:improving-move}
A node move $M$ is \emph{improving} if
\[
 g(M)>\frac{R}{2m^2}.
\]
\end{definition}

Several moves of the same node may together pass the improvement
test even if none passes it alone. We therefore also consider
sequences of moves of the same node, subject to a total transfer
of at most $\frac{1}{6m}$. 
We call a sequence \emph{valid} if the total weight subtracted
from each nonempty set $S$ is at most its initial weight $z_S$.
Throughout, we consider only valid sequences of node moves.
For a sequence $M_1,\ldots,M_k$, where
$M_i=(u,A_i,B_i,\delta_i)$, define its gain by
\[
 G=\sum_{i=1}^k
 \delta_i\left(L_u(B_i)-L_u(A_i)-\frac{1}{2}\right),
\]
with all scores evaluated at the cover $z$ before the sequence
is applied. We call the sequence \emph{improving} if
$G>\frac{R}{2m^2}$.

This evaluation at the initial cover is intentional. We first
construct and test the entire candidate sequence without changing
$z$. Only if it is improving do we apply the entire sequence, update $R\gets R+G$
once, and recompute the scores.

The same Taylor argument as in \eqref{eq:taylor-single} applies to the
whole sequence. Writing $d=\sum_{i=1}^k\delta_i$ and $z'$ for the
resulting cover, it gives
\begin{equation}\label{eq:taylor}
 \Phi(W,z)-\Phi(W,z')
 \ge G+\frac{d}{2}-3(m-1)d^2
 \ge G,
\end{equation}
where the last inequality uses $d\le\frac{1}{6m}$.
Thus the sequence's gain remains a lower bound on its budget
decrease despite the changes in scores during its application.

We next give a deterministic greedy procedure that determines
whether an improving sequence exists for a given node.

\paragraph{Finding an improving sequence greedily.}
Fix $u$. The gain per unit transferred increases with the
destination's score and decreases with the source's score.
We therefore sort the support sets containing $u$ (the sources)
by increasing score and those omitting $u$ (the destinations)
by decreasing score. Include $\varnothing$ among the destinations
with score zero.

We construct the candidate sequence without changing $z$.
We use temporary variables $c_S$ to record the unused portion of
each set's initial weight and $d$ to record the total weight
transferred. Initially, $c_S=z_S$ for nonempty sets,
$c_{\varnothing}=\infty$, and $d=0$.

Take the first source $A$ and destination $B$ with positive unused
weight. Stop if $L_u(B)-L_u(A)\le\frac{1}{2}$ or
$d=\frac{1}{6m}$. Otherwise, append the move $(u,A,B,\delta)$ with
\[
 \delta=\min\left\{c_A,c_B,\frac{1}{6m}-d\right\}.
\]
Decrease $c_A$ and, when $B\ne\varnothing$, $c_B$ by $\delta$.
Increase $d$ by $\delta$, skip exhausted sets, and repeat.
All scores remain fixed throughout this construction.

For any fixed total transfer, the gain depends only on the amounts
taken from each source and used at each destination. The two
sorted lists therefore maximize these contributions independently.
Since the gain per additional unit is nonincreasing, our stopping
rule maximizes the total gain and finds an improving sequence
whenever one exists for $u$.

\subsection{Pivot-Based Rounding}\label{sec:pivot-move}

In the previous subsection, we introduced improving sequences
of node moves. At the beginning of each iteration of
\cref{alg:pivot}, we set $R=0$ and apply improving greedy sequences
until none remains. 
Here the search ranges over all nodes $u\in W$. After applying
a sequence, we recompute the scores and search again, possibly
finding another improving sequence for the same node. We stop
only when no node admits an improving greedy sequence.

We then choose a pivot $w$ uniformly from $W$, sample a set
$S\ni w$ with probability $z_S$, and form a cluster around $w$.
Our inclusion decisions for positive
neighbors share a uniform threshold $U\sim\mathrm{Unif}(0,1)$,
so they may remain dependent even conditional on $w$ and $S$.
Each decision depends on this threshold, the distance from the
pivot, and membership in $S$, as specified in \cref{alg:pivot}.
All distances and sampling probabilities refer to the cover
after the node moves.

For positive neighbors, the inclusion probabilities inside and
outside $S$ are $p^+_{\mathrm{in}}$ and $p^+_{\mathrm{out}}$,
respectively. We use
\[
 \begin{aligned}
 p^+_{\mathrm{in}}(x)&=
 \begin{cases}
 1,&x<\frac{1}{2},\\
 \frac{13+2(5-6x)_+^2}{21},&x\ge\frac{1}{2},
 \end{cases}
 \qquad&p^+_{\mathrm{out}}(x)&=
 \begin{cases}
 1-\frac{4x^2(13-12x)}{7},&x<\frac{1}{2},\\
 0,&x\ge\frac{1}{2}.
 \end{cases}
 \end{aligned}
\]
We call a \pe{} \emph{short} if its distance is below
$\frac{1}{2}$ and \emph{long} otherwise.

Negative neighbors belonging to $S$ are always included.
Each negative neighbor outside $S$ is included independently
with probability
$$
 p^-(x)=\frac{3}{10}(1-x),
$$
using randomness independent of $U$.

\begin{algorithm}[htbp]
\caption{Pivot-based rounding}\label{alg:pivot}
\begin{algorithmic}[1]
 \Require The remaining nodes $W$ and a fractional cover $z$ of $W$.
 \State $\mathcal A\gets\varnothing$.
 \While{$W\ne\varnothing$}
  \State Set $R\gets0$ and apply improving greedy sequences of node moves until none remains.
  \State Choose $w$ uniformly from $W$ and set $C\gets\{w\}$.
  \State Sample $S\ni w$ with probability $z_S$ and independently draw $U\sim\mathrm{Unif}(0,1)$.
  \ForAll{$+$neighbors $u$ of $w$ in $W$}
   \If{$u\in S$}
    \State Include $u$ in $C$ if $1-U<p^+_{\mathrm{in}}(x_{wu})$.
   \Else
    \State Include $u$ in $C$ if $U<p^+_{\mathrm{out}}(x_{wu})$.
   \EndIf
  \EndFor
  \State Include in $C$ every $-$neighbor of $w$ belonging to $S$.
  \State Independently include each $-$neighbor $u\in W\setminus S$ with probability $p^-(x_{wu})$.
  \State $\mathcal A\gets\mathcal A\cup\{C\}$, \quad $W\gets W\setminus C$.
  \State Restrict $z$ to the new $W$.
 \EndWhile
 \State \Return $\mathcal A$.
\end{algorithmic}
\end{algorithm}
To bound the number of checked sequences of node moves, fix an iteration with
$m=|W|$. Every accepted sequence has gain $G>\frac{R}{2m^2}$
and updates $R\gets R+G$. After the first accepted sequence,
when $R$ attains its first nonzero value $R_0$, it therefore
at least doubles every $2m^2$ accepted sequences.
By \eqref{eq:taylor}, the actual budget decrease is at least
the accumulated gain $R$, so $R$ is bounded by the initial
budget of the iteration, which is $O(m^2)$.
Consequently, there are
$O(m^2\log(m^2/R_0))$ accepted sequences.
It is straightforward to verify that $-\log R_0$ is polynomial in the input size.
Thus, the number of accepted sequences is polynomial.
Since we check at most $m$ sequences before accepting a sequence or terminating, the number of checked sequences is polynomial as well.

Finally, each accepted greedy sequence increases the support
size by at most two: each exhausted source or destination
is replaced by at most one set and cannot be recreated by
the score ordering, while only the final source and destination
may remain partially used. Since polynomially many sequences
are accepted, the support remains polynomial in size. Each sequence can be constructed, checked and applied in
polynomial time.

\subsection{Analysis of Pivot-Based Rounding}\label{sec:pivot-proof}

Fix an iteration and condition on the history immediately after
the node moves and before sampling the pivot. Write $z$ for the
current cover.
Suppose that we have
\begin{equation}\label{eq:onepivot-goal}
\E[\cost_W(C)]\le \E[\Delta_W(C)]+R.
\end{equation}
By \eqref{eq:phi}, this gives
\[
 \E[\cost_W(C)+\Phi(W\setminus C,z^{W\setminus C})]
 \le\Phi(W,z)+R.
\]
By \eqref{eq:taylor}, the right-hand side is at most the budget at the start of the
iteration, before the node moves. Taking expectations and
summing over the iterations   proves \eqref{eq:pivot-goal}.

It therefore suffices to focus on a single iteration and prove \eqref{eq:onepivot-goal}.
Let $C$ be the cluster formed in this iteration. For $u\in W$,
write $\Pr_u$ for probability conditional on $u$ being chosen
as the pivot.

An edge $vw$ \emph{incurs a cost} if $vw\in E^+$ and
$|C\cap\{v,w\}|=1$, or if $vw\in E^-$ and $\{v,w\}\subseteq C$.
Define
\[
 \cost_u(v,w):=\Pr_u[vw\text{ incurs a cost}].
\]
When at least one endpoint of $vw$ belongs to $C$, the edge
disappears from the remaining instance and \emph{releases}
its budget. Define
\[
 \Delta_u(v,w)
 :=\Pr_u[C\cap\{v,w\}\ne\varnothing]\cdot b_{vw}.
\]
Thus $\cost_u(v,w)$ and $\Delta_u(v,w)$ are the expected cost
and released budget of $vw$, conditional on $u$ being the pivot.
We allow $u$ to be an endpoint of $vw$.

With the current cover $z$ fixed, both quantities depend only
on the edge signs and the cover restricted to $\{u,v,w\}$.
In particular, restricting $z$ to a smaller node set containing
these nodes leaves both quantities unchanged.

A set of three distinct nodes is a \emph{triangle}, and a
set of two distinct nodes is a \emph{degenerate triangle}.
For a triangle $T=\{u,v,w\}$, define
\[
 \begin{aligned}
 \cost(T)
 &:=\cost_u(v,w)+\cost_v(u,w)+\cost_w(u,v),\\
 \Delta(T)
 &:=\Delta_u(v,w)+\Delta_v(u,w)+\Delta_w(u,v).
 \end{aligned}
\]
For a degenerate triangle $T=\{u,v\}$, define
\[
 \begin{aligned}
 \cost(T)&:=\cost_u(u,v)+\cost_v(u,v),\\
 \Delta(T)&:=\Delta_u(u,v)+\Delta_v(u,v).
 \end{aligned}
\]
Throughout, $\sum_T$ ranges over all ordinary and degenerate
triangles, namely $\binom W3\cup\binom W2$. Since the pivot is
chosen uniformly from the $m$ nodes of $W$, linearity of
expectation gives
\[
 \begin{aligned}
 \E[\Delta_W(C)-\cost_W(C)]
 &=\frac{1}{m}\sum_{u\in W}
   \sum_{\{v,w\}\in\binom W2}
   \big(\Delta_u(v,w)-\cost_u(v,w)\big)\\
 &=\frac{1}{m}\sum_T\big(\Delta(T)-\cost(T)\big).
 \end{aligned}
\]
Consequently, \eqref{eq:onepivot-goal} is equivalent to
\[
 \sum_T\big(\Delta(T)-\cost(T)\big)\ge-mR.
\]
To prove this inequality, we introduce a \emph{charging function}
$h$.
It suffices to construct $h$ satisfying
\begin{equation}\label{eq:suffice-triangle}
 \sum_T h(T)\ge-mR,
 \qquad
 \cost(T)+h(T)\le\Delta(T)
 \quad\text{for every }T.
\end{equation}
We define $h(T)=h_{\mathrm{move}}(T)+h_{\mathrm{var}}(T)$.
The first term uses the node moves. The second is a variance
charge whose sum over ordinary and degenerate triangles is
nonnegative.

\subsection{The Node Move Charge}
In this subsection, we construct $h_{\mathrm{move}}$ so that
$$
\sum_T h_{\mathrm{move}} (T) \geq -mR.
$$
Before doing so, we use the fact that no
node admits an improving greedy sequence in the current cover to establish the following lemma.

\begin{lemma}[Valid sequences]\label[lemma]{lem:move}
For any node $u\in W$, consider any valid sequence of node moves
of $u$ with total transfer $d$, allowing $d>\frac{1}{6m}$.
Let $z'$ be the resulting fractional cover, with distances $x'$.
Then
$$
 \sum_{v\ne u}b'_{uv}(x_{uv}-x'_{uv})
 \le \frac{d}{2}
    +\max\{1,6md\}\frac{R}{2m^2},
$$
where all derivatives are evaluated at the current distances $x$.
\end{lemma}

\begin{proof}
Write the moves as $M_i=(u,A_i,B_i,\delta_i)$, so that
$d=\sum_i\delta_i$. By \cref{lem:move-effect}, their distance
changes add, giving
\[
 \sum_{v\ne u}b'_{uv}(x_{uv}-x'_{uv})
 =\sum_i\delta_i\big(L_u(B_i)-L_u(A_i)\big),
\]
with all scores evaluated at $z$.
Let $k=\max\{1,6md\}$ and replace each $\delta_i$ by $\delta_i/k$.
The resulting sequence is valid and transfers at most
$\frac{1}{6m}$ in total. By the definition of sequence gain,
its gain is
\[
 \frac{1}{k}\left(
   \sum_{v\ne u}b'_{uv}(x_{uv}-x'_{uv})-\frac{d}{2}
 \right).
\]
Since no node admits an improving greedy sequence, and the
greedy procedure finds an improving sequence whenever one exists,
this gain is at most $\frac{R}{2m^2}$. Multiplying by $k$ completes the proof.
\end{proof}

For the rest of this subsection, put $r=\frac{R}{2m^2}$.
We now apply \cref{lem:move} to specific sequences of node moves
and use the resulting inequalities to construct $h_{\mathrm{move}}$.
For each edge $e=uv$, we construct two sequences of node moves,
one of $u$ and one of $v$, and apply \cref{lem:move} to both.
Each sequence starts from the current cover $z$.

\paragraph{Positive edges.}
Let $e=uv\in E^+$ with $x_e>0$. Consider the support sets $A$
containing $u$ but not $v$ and the support sets $B$ containing
$v$ but not $u$. Each family has total weight $x_e$. Match these weights in portions $\delta\le\frac{1}{6m}$ and use moves $(u,A,B,\delta)$ to exhaust both families. This gives a valid sequence of
total transfer $x_e$. Interchanging $u$ and $v$ gives the second
sequence, starting again from $z$.

After applying the sequence of $u$, the two endpoints belong to
exactly the same sets. Summing the distance changes as in
\cref{lem:move-effect} gives
\[
 x'_e=0,\qquad x'_{uw}=x_{vw}\quad(w\ne u,v).
\]
Applying \cref{lem:move} therefore yields
\[
 x_e b'_e+
 \sum_{w\ne u,v}(x_{uw}-x_{vw})b'_{uw}
 \le\frac{x_e}{2}+\max\{1,6mx_e\}\,r.
\]
Adding the corresponding inequality for the sequence of
$v$ and dividing by two gives
\[
 x_e b'_e+
 \frac{1}{2}\sum_{w\ne u,v}
 (x_{uw}-x_{vw})(b'_{uw}-b'_{vw})
 \le\frac{x_e}{2}+\max\{1,6mx_e\}\,r.
\]
To control the normalized contributions when $x_e$ is small,
define
\[
 G_e=
 \sum_{w\ne u,v}
 \min\left\{3x_e,
 \frac{(x_{uw}-x_{vw})(b'_{uw}-b'_{vw})}{2x_e}\right\}.
\]
Therefore,
\[
 x_e(b'_e+G_e)
 \le\frac{x_e}{2}+\max\{1,6mx_e\}\,r.
\]
If $6mx_e\ge1$, the bound $b'_e>\frac{3}{4}$ from
\cref{lem:budgets}~(ii) gives $G_e\le6mr$.
If $6mx_e<1$ and $G_e>0$, the same inequality implies
$x_e<4r$. Consequently, $G_e\le3(m-2)x_e\le12mr$.
The bound also holds when $G_e\le0$. For $x_e=0$, define $G_e=0$.
Thus every positive edge satisfies
\begin{equation}\label{eq:positive-move-bound}
 G_e\le12mr.
\end{equation}

\paragraph{Negative edges.}
Let $e=uv\in E^-$. For each support set $A$ containing both
endpoints, transfer its weight $z_A$ through moves
$(u,A,\varnothing,\delta)$, splitting it into portions of at most
$\frac{1}{6m}$ when necessary. These moves remove $u$ from $A$
and put the corresponding membership weight on the singleton
$\{u\}$. This gives a valid sequence of total transfer $y_e$.
Interchanging $u$ and $v$ gives the second sequence, starting
again from $z$.

Recall that $y_{uvw} = \sum_{S\supseteq \{u,v,w\}} z_S$. After applying the sequence of $u$, no set contains both endpoints.
Again by \cref{lem:move-effect},
\[
 x'_e=1,\qquad
 x'_{uw}=x_{uw}+y_{uvw}\quad(w\ne u,v).
\]
Applying \cref{lem:move} therefore yields
\[
 -y_e b'_e-\sum_{w\ne u,v}y_{uvw}b'_{uw}
 \le\frac{y_e}{2}+\max\{1,6my_e\}\,r.
\]
Adding the corresponding inequality for the sequence of
$v$, and defining
\[
 G_e=-2y_e b'_e
     -\sum_{w\ne u,v}y_{uvw}
          (b'_{uw}+b'_{vw}),
\]
we obtain
\begin{equation}\label{eq:negative-move-bound}
 G_e\le y_e+2\max\{1,6my_e\}\,r
 \le y_e+12mr,
\end{equation}
where the last inequality uses $0\le y_e\le1$.

\paragraph{Constructing $h_{\mathrm{move}}$.}
Let $\isneg{e}=\1[e\in E^-]$. 
The inequalities
\eqref{eq:positive-move-bound} and \eqref{eq:negative-move-bound}
give the common bound
\[
 G_e\le\isneg{e}y_e+12mr.
\]
Choose weights $\mu_e\in[0,\frac{1}{3}]$ depending only on the
sign and distance of $e$. Their specific values will be given
later. Multiplying by $\mu_e$ and summing
over edges yields
$$
 \sum_{e\in\binom W2}\mu_e G_e \le\frac{1}{3}\sum_{e\in E^-\cap\binom W2}y_e +4mr\binom m2 \le\frac{1}{3}D(x)+(m-1)R,
$$
where the last inequality uses $r=\frac{R}{2m^2}$ and that negative edges
contribute $y_e$ to $D(x)$. Here, $D(x)$ is evaluated on the current cover,
summing only over edges within $W$. Consequently,
\begin{equation}\label{eq:aggregate-move-bound}
 \frac{1}{2}D(x)-\sum_{e\in\binom W2}\mu_e G_e
 \ge\frac{1}{6}D(x)-(m-1)R.
\end{equation}
We can decompose the left-hand side into ordinary and degenerate
triangle terms. For an ordinary triangle $T=\{u,v,w\}$ and
an edge of this triangle $e=uv$, define
\[
 H_e(T)=
 \begin{cases}
 \displaystyle
 \min\left\{3x_e,
 \frac{(x_{uw}-x_{vw})(b'_{uw}-b'_{vw})}{2x_e}\right\},
       &e\in E^+,\ x_e>0,\\[6pt]
 0,    &e\in E^+,\ x_e=0,\\
 -y_T(b'_{uw}+b'_{vw}),&e\in E^-.
 \end{cases}
\]
The definitions of $G_e$ give
\[
 G_e=
 \sum_{\substack{T\in\binom W3\\T\supset e}}H_e(T)
 -2\isneg{e}y_e b'_e.
\]
Substituting and grouping by triangles, we obtain
$$
\frac{1}{2}D(x)-\sum_e\mu_e G_e = \sum_{e\in\binom W2} \left(\frac{1}{2}d_e(x_e)+2\isneg{e}\mu_e y_e b'_e\right)-\sum_{T\in\binom W3}\sum_{e\in\binom T2}\mu_e H_e(T).
$$
We therefore define
\begin{equation}\label{eq:move-charge}
 \begin{aligned}
 h_{\mathrm{move}}(T)
 &=-\sum_{e\in\binom T2}\mu_e H_e(T)
 &&\text{for an ordinary triangle }T,\\
 h_{\mathrm{move}}(e)
 &=\frac{1}{2}d_e(x_e)+2\isneg{e}\mu_e y_e b'_e
 &&\text{for a degenerate triangle }e.
 \end{aligned}
\end{equation}
By \eqref{eq:aggregate-move-bound}, these definitions satisfy
$$
 \sum_T h_{\mathrm{move}}(T)
 =\frac{1}{2}D(x)-\sum_e\mu_e G_e
 \ge\frac{1}{6}D(x)-(m-1)R
 \ge-mR.
$$

\subsection{The Variance Charge}\label{sec:variance-charge}

We now construct $h_{\mathrm{var}}$ so that
\[
 \sum_T h_{\mathrm{var}}(T)\ge0.
\]
We use the nonnegativity of variance for construction.
Let $\alpha_{uv},\beta_{uv}$ be real weights depending
only on $y_{uv}$ and the sign of $uv$.
For each potential pivot $w$, define
$$
 A_w=\sum_{u\in W\setminus \{w\}}\alpha_{wu}
       \big(\1_{\{u\in S\}}-y_{wu}\big),
 \qquad
 B_w=\sum_{u\in W\setminus \{w\}}\beta_{wu}
       \big(\1_{\{u\in S\}}-y_{wu}\big).
$$
Throughout this subsection, $\E_w$ and $\operatorname{Var}_w$
are conditional on $w$ being the pivot.
Since $\Pr_w[u\in S]=y_{wu}$ and $\Pr_w[u,v\in S] = y_{uvw}$, we have
\[
 \E_w[A_w]
 =\sum_{u\in W\setminus\{w\}}
   \alpha_{wu}\big(\Pr_w[u\in S]-y_{wu}\big)
 =0.
\]
Expanding the square therefore gives
$$
\Var_w(A_w)
=\sum_{u\in W\setminus\{w\}}
 \alpha_{wu}^2y_{wu}(1-y_{wu})+
2\sum_{\{u,v\}\subseteq W\setminus\{w\}}
\alpha_{wu}\alpha_{wv}(y_{uvw}-y_{wu}y_{wv})
\ge0,
$$
where the second sum is over unordered
pairs of distinct nodes. Summing this over all pivots $w$ we get
\begin{equation}\label{eq:alpha-charge-sum}
 \frac12\sum_{w\in W}\Var_w(A_w)=\sum_{e\in\binom W2}\alpha_e^2y_e(1-y_e)
 +\sum_{T\in\binom W3}\sum_{\mathrm{cyc}}
   \alpha_{uv}\alpha_{uw}(y_{uvw}-y_{uv}y_{uw})
 \ge0,
\end{equation}
where, for each triangle $T=\{u,v,w\}$, the cyclic sum runs
over the three choices of pivot. The same calculation with $\beta$ gives
\begin{equation}\label{eq:beta-charge-sum}
 \frac12\sum_{w\in W}\Var_w(B_w)=\sum_{e\in\binom W2}\beta_e^2y_e(1-y_e)
 +\sum_{T\in\binom W3}\sum_{\mathrm{cyc}}
   \beta_{uv}\beta_{uw}(y_{uvw}-y_{uv}y_{uw})
 \ge0.
\end{equation}
These two variances account for the correlations introduced
by sampling the set $S$. We now introduce a third variance to
account for the correlations introduced by the shared threshold $U$.
Let $\rho_e\in[0,1]$ be a cutoff depending only on $y_e$ and
the sign of $e$. Put
\[
 t_e=\1_{\{e\text{ is not a long positive edge}\}},
 \qquad
 f_\rho(U)=\1_{\{U>1-\rho\}}-\rho,
\]
and define
\[
 C_w=\sum_{u\in W\setminus\{w\}}
       \big(\1_{\{u\in S\}}-t_{wu}\big)f_{\rho_{wu}}(U).
\]
Since $U$ is independent of $S$ and uniform, $\E_w[f_{\rho_{wu}}(U)\mid S]=0$ and $\E_w[C_w\mid S]=0$. Therefore,
\[
 \E_w\big[
 f_{\rho_{wu}}(U)f_{\rho_{wv}}(U)\mid S
 \big]
 =\min\{\rho_{wu},\rho_{wv}\}-\rho_{wu}\rho_{wv}.
\]
Expanding the square therefore gives
\[
 \begin{aligned}
 \operatorname{Var}_w(C_w)
 &=\sum_{u\in W\setminus\{w\}}
   \rho_{wu}(1-\rho_{wu})
   \big(t_{wu}(1-y_{wu})+(1-t_{wu})y_{wu}\big)\\
 &\quad+
 2\sum_{\{u,v\}\subseteq W\setminus\{w\}}
   \big(\min\{\rho_{wu},\rho_{wv}\}-\rho_{wu}\rho_{wv}\big)
 \cdot
   \big(y_{uvw}-t_{wu}y_{wv}-t_{wv}y_{wu}
                         +t_{wu}t_{wv}\big)
 \ge0.
 \end{aligned}
\]
Summing over pivots and grouping by ordinary and degenerate
triangles gives
\begin{equation}\label{eq:threshold-charge-sum}
 \begin{aligned}
 \frac{1}{2}\sum_{w\in W}\Var_w(C_w) & =\sum_{e\in\binom W2}\rho_e(1-\rho_e)
       \big(t_e(1-y_e)+(1-t_e)y_e\big)\\
 &\quad+\sum_{T\in\binom W3}\sum_{\mathrm{cyc}}
   \big(\min\{\rho_{uv},\rho_{uw}\}-\rho_{uv}\rho_{uw}\big)\cdot
   \big(y_{uvw}-t_{uv}y_{uw}-t_{uw}y_{uv}+t_{uv}t_{uw}\big)\ge0,
 \end{aligned}
\end{equation}
where, for each triangle $T=\{u,v,w\}$, the cyclic sum runs
over the three choices of pivot.

Choose $\gamma\ge0$. We add
\eqref{eq:alpha-charge-sum}, \eqref{eq:beta-charge-sum},
and $\gamma$ times \eqref{eq:threshold-charge-sum}.
For $T=\{u,v,w\}$, write the combined contribution at pivot $u$ as
\[
 \begin{aligned}
 V_{uv,uw}
 &=(\alpha_{uv}\alpha_{uw}+\beta_{uv}\beta_{uw})
       (y_{uvw}-y_{uv}y_{uw})\\
 &\quad+\gamma
   \big(\min\{\rho_{uv},\rho_{uw}\}-\rho_{uv}\rho_{uw}\big)
   \big(y_{uvw}-t_{uv}y_{uw}-t_{uw}y_{uv}+t_{uv}t_{uw}\big).
 \end{aligned}
\]
For a degenerate triangle $e$, put
\[
 V_{ee}
 =(\alpha_e^2+\beta_e^2)y_e(1-y_e)
 +\gamma\rho_e(1-\rho_e)
       \big(t_e(1-y_e)+(1-t_e)y_e\big).
\]
The sum of the three inequalities is therefore
$$
\sum_{e\in\binom W2}V_{ee}
+\sum_{T\in\binom W3}\sum_{\mathrm{cyc}}V_{uv,uw}=
\frac{1}{2}\sum_{w\in W}
\left(
\Var_w(A_w)+\Var_w(B_w)+\gamma\Var_w(C_w)
\right)
\ge0.
$$

We consequently define
\begin{equation}\label{eq:variance-charge}
 \begin{aligned}
 h_{\mathrm{var}}(T)
 &=\frac{4}{3}\sum_{\mathrm{cyc}}V_{uv,uw}
 &&\text{for an ordinary triangle }T=\{u,v,w\},\\
 h_{\mathrm{var}}(e)
 &=\frac{4}{3}V_{ee}
 &&\text{for a degenerate triangle }e.
 \end{aligned}
\end{equation}
These definitions give
$$
 \sum_T h_{\mathrm{var}}(T)
 =
 \frac{2}{3}\sum_{w\in W}
 \left(
 \Var_w(A_w)+\Var_w(B_w)+\gamma\Var_w(C_w)
 \right)
 \ge0,
$$
where the sum includes ordinary and degenerate triangles.
The parameters $\alpha,\beta,\rho,\gamma$ will be specified
with the local triangle inequalities.

\subsection{The Local Inequalities}\label{sec:local-inequalities}

By \eqref{eq:suffice-triangle}, it remains to choose the parameters
$\mu_e,\alpha_e,\beta_e,\rho_e$ for all edges $e$, and $\gamma$ so that
\[
 \cost(T)+h(T)
 \le\Delta(T)
\]
for every ordinary and degenerate triangle.
These inequalities depend only on the signs, distances and
triple mass of the triangle. For a degenerate triangle, they
depend only on the sign and distance of its edge.

\begin{lemma}[Local inequalities]\label[lemma]{lem:local-inequalities}
For the parameters in \cref{app:triangle-weights}, every ordinary
and degenerate triangle $T$ satisfies
\[
 \cost(T)+h(T)\le\Delta(T).
\]
\end{lemma}
The details of the computer-assisted proof are given in \cref{app:triangle-weights}. This completes the proof of \cref{thm:cover}.

\paragraph{Summary.}
By \cref{lem:prefix}, it suffices to prove \eqref{eq:pivot-goal}.
We reduced this to the single-iteration inequality
\eqref{eq:onepivot-goal}, and then to the local triangle inequalities
\eqref{eq:suffice-triangle}.
We constructed the required charging function by combining the move
and variance charges defined in \eqref{eq:move-charge} and
\eqref{eq:variance-charge}.
Finally, \cref{lem:local-inequalities} establishes the local
inequalities, completing the proof.

\section{Beyond \texorpdfstring{$4/3$}{4/3}}\label{sec:below}

So far we obtained a rounding of the cluster LP that matches its integrality gap.
In order to improve the approximation, in this section we introduce a new relaxation of \CC{}, the sign SDP.
Furthermore, we prove our main theorem (\cref{thm:main}), by assuming that:
\begin{itemize}
    \item we can find solutions to the sign SDP and the cluster LP with nearly identical $x$ distances (which follows from the machinery of~\cite{CCLLNV24arxiv}, as we show in \cref{app:solvingTheClusterLP}),
    \item we can round the sign SDP sufficiently well (as we prove in \cref{sec:sdp-rounding}).
\end{itemize}
Throughout \cref{sec:below,sec:sdp-rounding}, we fix $\eta=10^{-16}$,
and call an edge $e$ \emph{short} if it is a \pe{} with $x_{e} \le \eta$, \emph{middle} if it is a \pe{} with $|x_e-1/2| \le \eta$, and \emph{far} if it is a \me{} with $x_e \ge 1-\eta$. 
For a vector $x$ of distances, we write $B=B_\eta(x)$ for the number of bad edges.

\subsection{The Sign SDP}\label{sec:sign-sdp}

The sign SDP has a distance $x_e\in[0,1]$ for every edge $e$, a symmetric \emph{sign matrix} $\Sigma$ with rows and columns indexed by the edges, and a variable $x_T$ for every triangle $T$. Its constraints are
\begin{align}
  &\min \obj(x) \qquad\text{ s.t. }\\
  &\Sigma_{ee}=1 &&\text{for all edges $e$},\label{eq:sdp-entries}\\
  &\Sigma\succeq0, \label{eq:sdp-psd}\\
  &\tfrac12(1-\Sigma_{ef})=x_g-x_T\quad\text{and}\quad0\le x_T\le x_e+x_f-x_g &&\text{for every triangle $T$ and}\notag\\
  & &&\text{every ordering $e,f,g$ of its edges}.\label{eq:sdp-triangle}
\end{align}
In particular, $x$ satisfies the triangle inequality.
We adopt the standard convention of ignoring arbitrarily small
additive errors arising from solving semidefinite programs%
\footnote{See, for example, the book \emph{The Design of Approximation Algorithms} by Williamson and Shmoys~\cite[Section~6.1]{shmoyswilliamson}: ``We will usually
ignore the additive error when discussing semidefinite programs and assume that the SDPs can
be solved exactly, since the algorithms we will use do not assume exact solutions, and one can
usually analyze the algorithm that has additive error in the same way with only a small loss in
performance guarantee.''}.

\begin{lemma}[Integral solutions]\label{lem:integral}
Let $\cl$ be a clustering. Let $x_e=1$ if $\cl$ separates
the endpoints of $e$ and $x_e=0$ otherwise, and let $x_T=1$
if $T$ meets three clusters and $x_T=0$ otherwise.
Let $\Sigma=ss^\top$, where $s_e=1-2x_e$.
Then $(x,\Sigma,(x_T))$ is a feasible solution to the sign SDP
with $\obj(x)=\obj(\cl)$.
\end{lemma}
\begin{proof}
Clearly, \eqref{eq:sdp-entries} holds, and $\Sigma\succeq0$
since $y^\top\Sigma y=(s^\top y)^2\ge0$ for every vector $y$.
Fix a triangle $T$ and an ordering $e,f,g$ of its edges.
If $T$ meets three clusters, then $s_es_f=1$ and $x_g=x_T=1$.
Otherwise, $x_T=0$, and $s_es_f=-1$ if and only if exactly
one of $e$ and $f$ is cut. Since $T$ meets at most two clusters,
this happens if and only if $g$ is cut.
In both cases, the equation in \eqref{eq:sdp-triangle} holds.
The inequality holds since $x_e+x_f-x_g=1$ when $T$ meets
three clusters, and by the triangle inequality otherwise.
\end{proof}

We now state two results that are sufficient to prove \cref{thm:main}.
The first one follows from the machinery of~\cite{CCLLNV24arxiv}.
As such, we defer its proof to \Cref{app:solvingTheClusterLP}.

\begin{restatable}[Simultaneous sign SDP and cluster LP]{lemma}{common}\label{lem:common}
Fix $\eps\in(0,1/10)$. There is a randomized algorithm running in expected polynomial time that computes a deterministic solution $(x,\Sigma,(x_T))$ of the sign SDP with $\obj(x)\le(1+\eps)\opt$, and a random polynomial-size solution to the cluster LP $(z,\hat x)$ such that:
\[
  \E\Big[\sum_e|\hat x_e-x_e|\Big]\le\eps\opt.
\]
\end{restatable}

The second result is the rounding of the sign SDP.

\begin{lemma}[Rounding the sign SDP]\label{lem:sdp-rounding}
There is a randomized algorithm that, given a solution $(x,\Sigma,(x_T))$ of the sign SDP, returns a clustering $\cl$ with
\[
  \E[\obj(\cl)]\le1.05\obj(x)+2\cdot10^{9}B.
\]
Its expected running time is polynomial in the size of the solution.
\end{lemma}

We now show how these two results imply \cref{thm:main}.

\begin{proof}[Proof of \cref{thm:main}]
Recall that $\eta = 10^{-16}$, and let
\[
  \omega=10^{-4},
  \qquad\delta=\omega\left(\eta/2\right)^3,\qquad\tau=\frac\delta{2\cdot10^{9}+\delta},\qquad\eps=\frac\tau{100}.
\]
We run the algorithm of \cref{lem:common} with this $\eps$. It returns a solution $(x,\Sigma,(x_T))$ of the sign SDP and a fractional cover with distances $\hat x$. We round the cover with \cref{thm:cover} to obtain $\cl_1$, and the solution of the sign SDP with \cref{lem:sdp-rounding} to obtain $\cl_2$. We return the cheaper of the two.

We have $\obj(\hat x)\le\obj(x)+\sum_e|\hat x_e-x_e|$. Consider an edge that is $\eta$-bad for $x$ but not $(\eta/2)$-bad for $\hat x$. Its distance under $x$ is more than $\eta$ away from every critical distance of its sign, and under $\hat x$ it is within $\eta/2$ of one. Thus it contributes more than $\eta/2$ to $\sum_e|\hat x_e-x_e|$, and so $B_{\eta/2}(\hat x)\ge B_{\eta}(x)-2\sum_e|\hat x_e-x_e|/\eta$. By \cref{thm:cover} and \eqref{eq:bad-discount}
\[
  \E[\obj(\cl_1)\mid\hat x]\le\tfrac43\obj(\hat x)
  -\delta B_{\eta/2}(\hat x)\le
  \tfrac43\left(\obj(x)+\sum_e|\hat x_e-x_e|\right)
  -\delta B_{\eta}(x)+\tfrac{2\delta}\eta\sum_e|\hat x_e-x_e|.
\]
\cref{lem:common} and the law of total expectation give $\E[\obj(\cl_1)]\le\frac43\obj(x)-\delta B_{\eta}(x)+2\eps\opt$, since $\frac43+\frac{2\delta}\eta\le2$.
By \cref{lem:sdp-rounding}, $\E[\obj(\cl_2)]\le1.05\obj(x)+2\cdot10^{9}B_{\eta}(x)$. We bound the expected minimum cost of the two clusterings by the average with weights $1-\tau$ and $\tau$. By the choice of $\tau$, the terms in $B_{\eta}(x)$ cancel:
\[
  \E[\min\{\obj(\cl_1),\obj(\cl_2)\}]
  \le\left(\tfrac43-\tfrac43\tau+1.05\tau\right)\obj(x)+2\eps\opt
  \le\left(\tfrac43-\tfrac14\tau\right)\opt.
\]
Here we used $\obj(x)\le(1+\eps)\opt$. This proves the theorem as
$\tau/4>10^{-63}$. All steps run in expected polynomial time.
\end{proof}

\section{Rounding the Sign SDP}\label{sec:sdp-rounding}

In this section, we prove \cref{lem:sdp-rounding}. We fix a solution $(x,\Sigma,(x_T))$ of the sign SDP and the constants
\[
  \eta=10^{-16},\qquad\gamma=5\cdot10^{-8},\qquad p_\bot=10^{-6}.
\]

Recall that an edge $e$ is \emph{short} if it is a \pe{} with $x_{e} \le \eta$, \emph{middle} if it is a \pe{} with $|x_e-1/2| \le \eta$, and \emph{far} if it is a \me{} with $x_e \ge 1-\eta$. 
We also treat every node as short to itself.

Let $m$ be the number of middle edges and $B$ the number of bad edges. For a node $v$, let $N^\md_v$ be the set of nodes joined to $v$ by a middle edge, $m_v=|N^\md_v|$, and $B_v$ the number of bad edges at $v$. Let $D_v$ be the number of nodes that are not far from $v$, including $v$ itself. Thus $m_v<D_v$, $\sum_vm_v=2m$, and $\sum_vB_v=2B$.

\subsection{Sign Vectors and their Geometry}\label{sec:geometry}

Let $\sv_e$ be unit vectors with
$\langle\sv_e,\sv_f\rangle=\Sigma_{ef}$,
which we call the \emph{sign vectors}.
Such vectors exist since $\Sigma$ is positive semidefinite
with unit diagonal, and can be computed in polynomial time.

\begin{lemma}[Geometry]\label{lem:geometry}
Let $T$ be a triangle with edges $e,f,g$.
\begin{enumerate}[label=\textup{(\roman*)}]
  \item $\|\sv_e-\sv_f\|^2=4(x_g-x_T)$.
\end{enumerate}
Suppose that $e$ and $f$ are middle.
\begin{enumerate}[label=\textup{(\roman*)},resume]
  \item If $g$ is short, then $\|\sv_e-\sv_f\|\le\gamma$.
  \item If $g$ is far, then $\|\sv_e+\sv_f\|\le\gamma$.
  \item If $g$ is middle, then $\langle\sv_e,\sv_f\rangle\ge-2\eta$ and $\|\sv_e+\sv_f\|\ge1$. Moreover, the three distances between the sign vectors of $e$, $f$ and $g$ differ pairwise by at most $\gamma$.
\end{enumerate}
Finally, the following holds for any triangle.
\begin{enumerate}[label=\textup{(\roman*)},resume]
  \item If $T$ has no bad edge and some short edge, then its other two edges are both short, both middle, or both far.
\end{enumerate}
\end{lemma}
\begin{proof}
\textup{(i)} By \eqref{eq:sdp-triangle}, we have $\|\sv_e-\sv_f\|^2=2-2\Sigma_{ef}=4(x_g-x_T)$.

\textup{(ii)} We have $x_g-x_T\le x_g\le\eta$, so $\|\sv_e-\sv_f\|^2\le4\eta\le\gamma^2$.

\textup{(iii)} By \eqref{eq:sdp-triangle}, $x_T\le x_e+x_f-x_g\le3\eta$. Thus $\|\sv_e-\sv_f\|^2\ge4(1-4\eta)$, and $\|\sv_e+\sv_f\|^2=4-\|\sv_e-\sv_f\|^2\le16\eta\le\gamma^2$.

\textup{(iv)} Since $x_g\le\frac12+\eta$ and $x_T\ge0$, we have $\|\sv_e-\sv_f\|^2\le2+4\eta$. This gives $\langle\sv_e,\sv_f\rangle = 1 - \|\sv_e-\sv_f\|^2/2\ge-2\eta$ and $\|\sv_e+\sv_f\|^2\ge2-4\eta\ge1$.

Furthermore $|\|\sv_e-\sv_f\|-\|\sv_e-\sv_g\|| \le \sqrt{|\|\sv_e-\sv_f\|^2-\|\sv_e-\sv_g\|^2|} = \sqrt{4|x_g-x_f|} \le \sqrt{8\eta}$, where the last inequality follows from $e,f,g$ being middle. But $\sqrt{8\eta} \le \gamma$.

\textup{(v)} By the triangle inequality, the distances of the other two edges differ by at most $\eta$. Each of them is short, middle or far, and the distance ranges $[0,\eta]$, $[\frac12-\eta,\frac12+\eta]$ and $[1-\eta,1]$ of these types are more than $\eta$ apart.
\end{proof}

We use the following standard fact about hyperplane rounding~\cite[Lemma~3.2]{GW95}. For unit vectors $\mathbf a,\mathbf b$ and a standard Gaussian vector $\gv$, the signs of $\langle\gv,\mathbf a\rangle$ and $\langle\gv,\mathbf b\rangle$ differ with probability $\angle(\mathbf a,\mathbf b)/\pi$.
Since $\sin t\ge2t/\pi$ for $t\in[0,\pi/2]$, using $t=\angle(\mathbf a,\mathbf b) / 2$ gives
\begin{equation}\label{eq:hyperplane}
  \Pr\big[\sgn\langle\gv,\mathbf a\rangle\ne\sgn\langle\gv,\mathbf b\rangle\big]
  = 2t/\pi
  \le \sin t
  = \tfrac12\|\mathbf a-\mathbf b\|,
\end{equation}
where the last equality follows from $\|\mathbf a-\mathbf b\|^2 = \|\mathbf a\|^2 + \|\mathbf b\|^2 - 2\langle \mathbf a,\mathbf b \rangle = 2 - 2\cos (2t) = 4 \sin^2 t$.

\subsection{Wide Triangles}\label{sec:references}

For a triangle $T$ of three middle edges, let $\ell_T$ be the largest distance between two of its sign vectors. We call $T$ \emph{wide} if $\ell_T>20\gamma$. By \cref{lem:geometry}(iv), every two sign vectors of a wide triangle are at distance more than $19\gamma$. We fix an arbitrary corner $a_T$ of each wide triangle $T$. Let $m_2(T)$ be the second largest of the numbers $m_a$ over the corners $a$ of $T$. Let
\begin{align*}
  B_T&=\{v\in V:\text{some edge between $v$ and a corner of $T$ is bad}\},\\
  S_T&=\{v\in V\setminus B_T:N^\md_v\cap T\ne\emptyset\}.
\end{align*}
Therefore, each node in $S_T$ has at least one middle edge towards $T$, and all its edges towards $T$ are short, middle, or far (but not bad).
We say that the nodes of $S_T$ are \emph{eligible} for $T$.
Notice that every corner of $T$ is eligible for $T$, since $T$ has three middle edges.

\begin{lemma}[Wide triangles]\label{lem:wide}
Let $T$ be a wide triangle.
\begin{enumerate}[label=\textup{(\roman*)}]
  \item For every $v\in S_T$, there are distinct corners $b,c\in N^\md_v\cap T$ with $\|\sv_{vb}-\sv_{vc}\|>8\gamma$.
  \item $|S_T|\le2m_2(T)$, and every middle edge with exactly one endpoint in $S_T$ has its other endpoint in $B_T$.
  \item If $v,w\in S_T$ and $vw$ is far, then at every corner $a$ of $T$, the edges $va$ and $wa$ are both middle, or one is short and the other far.
\end{enumerate}
\end{lemma}
\begin{proof}
\textup{(i)} If $v$ is a corner, take the other two corners; then $\|\sv_{vb}-\sv_{vc}\|>19\gamma>8\gamma$. Thus we can assume $v\notin T$.

Suppose $vb$ is the only middle edge from $v$ to $T$.
A short edge from $v$ to a corner forces the other two edges from $v$ to $T$ to be middle, by \cref{lem:geometry}(v).
Therefore, if $vb$ is the only middle edge from $v$ to $T$, then the other two are far: in this case we apply \cref{lem:geometry}(iii) to the triangles $vba$ and $vbc$, which gives $\|\sv_{vb}+\sv_{ba}\|\le\gamma$ and
$\|\sv_{vb}+\sv_{bc}\|\le\gamma$.
By the triangle inequality,
\[
\|\sv_{ba}-\sv_{bc}\|
\le \|\sv_{ba}+\sv_{vb}\|+\|\sv_{vb}+\sv_{bc}\|
\le 2\gamma,
\]
contradicting the fact that $T$ is wide.

Now suppose $vb$ and $vc$ are the only middle edges from $v$ to $T$, and let $a$ be the third corner. If $va$ is short, then $\sv_{vb}$ and $\sv_{vc}$ are within $\gamma$ of $\sv_{ab}$ and $\sv_{ac}$, by \cref{lem:geometry}(ii).
By triangle inequality $\|\sv_{vb}-\sv_{vc}\|\ge \|\sv_{ab}-\sv_{ac}\| - \|\sv_{vb}-\sv_{ab}\| - \|\sv_{vc}-\sv_{ac}\| > 19\gamma-\gamma-\gamma = 17\gamma > 8\gamma$.
If $va$ is far, they are within $\gamma$ of $-\sv_{ab}$ and $-\sv_{ac}$, by \cref{lem:geometry}(iii). By triangle inequality $\|\sv_{vb}-\sv_{vc}\|\ge \|\sv_{ab}-\sv_{ac}\| - \|\sv_{vb}+\sv_{ab}\| - \|\sv_{vc}+\sv_{ac}\| > 19\gamma-\gamma-\gamma = 17\gamma > 8\gamma$.

Finally, suppose all three edges from $v$ to $T$ are middle and their sign vectors have pairwise distances at most $8\gamma$. In each triangle $vbc$, \cref{lem:geometry}(iv) gives $\|\sv_{bc}-\sv_{vb}\|\le 9\gamma$. This puts the sign vectors of the two edges of $T$ at $b$ within $18\gamma$ of each other, contradicting that their distance should be more than $19\gamma$.

\textup{(ii)} By (i), every $v\in S_T$ has middle edges to two corners, and hence to one of the two corners with the smallest numbers $m_a$. This gives $|S_T|\le2m_2(T)$.
Now let $w\notin S_T\cup B_T$.
Thus all edges from $w$ to $T$ are short or far, and none is middle or bad. A short one would force two middle ones, so all three are far. Suppose $vw$ is middle for some $v\in S_T$, and take $b,c$ as in (i). By \cref{lem:geometry}(iii) on the triangles $vwb$ and $vwc$, both $\sv_{vb}$ and $\sv_{vc}$ are within $\gamma$ of $-\sv_{vw}$. This contradicts (i).

\textup{(iii)} First suppose $va$ is far for some corner $a$, and suppose $wb$ is far for some corner $b$. By (i), $v$ has middle edges to the two corners other than $a$, and $w$ to the two corners other than $b$. So some corner $c\notin\{a,b\}$ is joined to both $v$ and $w$ by middle edges. By \cref{lem:geometry}(iii), the consecutive vectors in
\[
  \sv_{ac},\quad-\sv_{vc},\quad\sv_{wc},\quad-\sv_{bc}
\]
are at distance at most $\gamma$, using the far edges $va$, $vw$ and $wb$. So $\|\sv_{ac}+\sv_{bc}\|\le3\gamma$. This is impossible: if $a=b$ the left side is $2$, and otherwise it is at least $1$ by \cref{lem:geometry}(iv). Thus no edge from $w$ to $T$ is far.
Let $b,c$ be the corners other than $a$. The edges $vb$ and $vc$ are middle. The edge $wb$ (resp. $wc$) is middle too, since if it was short it would make $vw$ and $vb$ (resp. $vc$) of the same type, by \cref{lem:geometry}(v). 
For $k\in\{b,c\}$, we get
\[
\|\sv_{ak}-\sv_{wk}\|
\le \|\sv_{ak}+\sv_{vk}\|+\|\sv_{vk}+\sv_{wk}\|
\le 2\gamma,
\]
where the first inequality follows from the triangle inequality
and the second from \cref{lem:geometry}(iii) applied to the
triangles $avk$ and $vwk$, since $av$ and $vw$ are far.
If $wa$ were middle, \cref{lem:geometry}(iv) on the triangle $wak$ would put $\sv_{wa}$ within $2\gamma + \gamma = 3\gamma$ of $\sv_{ak}$ for both $k\in\{b,c\}$. This would put $\sv_{ab}$ and $\sv_{ac}$ within $6\gamma$ of each other, contradicting that they are more than $19\gamma$ apart.
Thus $wa$ is short, as needed.

By symmetry, the claim holds if some edge from $v$ or $w$ to $T$ is far. Otherwise, all edges from $v$ and $w$ to $T$ are short or middle. If one of them, say $va$, were short, then $vw$ and $wa$ would have the same type by \cref{lem:geometry}(v), so $wa$ would be far. Thus all of them are middle.
\end{proof}

\subsection{The Algorithm}\label{sec:sdp-algorithm}

Every node $v$ receives a \emph{reference} $\refr(v)$, which is either a wide triangle $T$ with $v\in S_T$ or the symbol $\bot$. We call $v$ \emph{unassigned} if $\refr(v)=\bot$. Let $m_{\ne}$ be the number of middle edges whose endpoints have different references. We choose the references by a local search on the objective
\[
  F=m_{\ne}+p_\bot\sum_{v:\,\refr(v)=\bot}m_v,\qquad\text{where}\quad p_\bot=10^{-6}.
\]
In words, we pay $1$ for every middle edge whose endpoints have different references, and $p_\bot$ for every unassigned endpoint of a middle edge\footnote{For the knowledgeable reader, this is an instance of uniform metric labeling, and our local search is in fact directly inspired by~\cite{boykov}.}.
The local search has one move per wide triangle. The \emph{move for $T$} sets $\refr(v)=T$ for every unassigned node $v\in S_T$. Assigned nodes never change their reference.


\begin{algorithm}[htbp]
\caption{Rounding the sign SDP}\label{alg:sdp}
\begin{algorithmic}[1]
 \Require A solution $(x,\Sigma,(x_T))$ of the sign SDP.
 \Ensure A clustering $\cl$ of $V$.
 \State Set $\refr(v)\gets\bot$ for every node $v$, and fix an arbitrary order of the wide triangles.
        \label{line:unassigned}
 \While{some move strictly decreases $F$}
        \label{line:local-search}
  \State Perform the first such move in the fixed order.
 \EndWhile
 \State Sample a standard Gaussian vector $\gv$.
        \label{line:gauss}
 \State Set $\sigma_{uv}\gets\sgn\langle\gv,\sv_{uv}\rangle$
        for every middle edge $uv$, with $\sgn0=1$.
 \State Set $\sigma_{uv}\gets+1$ for short edges and for $u=v$,
        and $\sigma_{uv}\gets-1$ for far and bad edges.
 \ForAll{edges $uv$}\label{line:signing}
  \If{$uv$ is middle and $\refr(u)=\refr(v)=T\ne\bot$}
   \State $a\gets a_T$, \quad
          $H_{uv}\gets\sigma_{ua}\sigma_{va}$.
  \Else
   \State $H_{uv}\gets\sigma_{uv}$.
  \EndIf
 \EndFor
 \State Set $H_{vv}\gets+1$ for every node $v$.
 \State \Return the clustering $\cl$ obtained by running
        \textsc{Pivot}~\cite{ACN08} on $H$.
        \label{line:pivot}
\end{algorithmic}
\end{algorithm}

We call $H$ the \emph{signing}, and note that only middle edges can have $H_{uv}\ne\sigma_{uv}$.

From now on, the references are those at the end of the local search, and $m_{\ne}$ refers to them. Let $U$ be the set of unassigned nodes, and let $A_T=S_T\cap U$ for every wide triangle $T$.

\begin{lemma}[Local search]\label{lem:local-search}
The local search satisfies the following.
\begin{enumerate}[label=\textup{(\roman*)}]
  \item $m_{\ne}\le2p_\bot m$.
  \item For every wide triangle $T$,
  \begin{equation}\label{eq:unassigned}
    p_\bot\sum_{v\in A_T}m_v\le|A_T|\,|B_T|\le2m_2(T)\,|B_T|.
  \end{equation}
  \item It performs at most $n$ moves.
\end{enumerate}
\end{lemma}
\begin{proof}
\textup{(i)} Initially, all references are $\bot$, so $m_{\ne}=0$ and $F=p_\bot\sum_vm_v=2p_\bot m$. Every move decreases $F$, so in the end $m_{\ne}\le 2p_\bot m$.

\textup{(ii)} Consider the move for $T$: it changes only the references of the nodes in $A_T$, and it saves $p_\bot\sum_{v\in A_T}m_v$ in penalties. A middle edge between $A_T$ and an assigned node already has endpoints with different references. A middle edge inside $A_T$ keeps equal references. Thus $m_{\ne}$ grows only through middle edges between $A_T$ and $U\setminus A_T$. The set $U\setminus A_T$ is disjoint from $S_T$, so these edges end in $B_T$ by \cref{lem:wide}(ii), and there are at most $|A_T||B_T|$ of them. 
At the end of the local search, this move does not decrease $F$ (otherwise the local search would continue), so $p_\bot\sum_{v\in A_T}m_v \le |A_T||B_T|$. Finally, $|A_T|\le|S_T|\le2m_2(T)$ by \cref{lem:wide}(ii).

\textup{(iii)} Every performed move assigns at least one node, and assigned nodes stay assigned.
\end{proof}

\begin{lemma}[Sign changes]\label{lem:sign-changes}
Every middle edge has $H=-1$ with probability at most $\frac12+\eta$. Consequently, the expected number of edges whose sign under $H$ differs from their input sign is at most $(\frac12+\eta)m+B$.
\end{lemma}
\begin{proof}
Let $uv$ be middle. If the algorithm sets $H_{uv}=\sigma_{uv}$ directly, then $H_{uv}=-1$ with probability exactly $\frac12$. Otherwise $H_{uv}=\sigma_{ua}\sigma_{va}$ for $a=a_T$, where $u,v\in S_T$. The edges $ua$ and $va$ are not bad, since $u,v\notin B_T$.
If exactly one of them is middle, the product is $-1$ with probability exactly $1/2$.
If neither is middle, then both must be far by
\cref{lem:geometry}(v), since $uv$ is middle.
Thus the product is $+1$.
If both are middle, \cref{lem:geometry}(iv) on the triangle $uva$ gives $\langle\sv_{ua},\sv_{va}\rangle\ge-2\eta$.
Then the two signs differ with probability at most
\[
  \frac{\arccos(-2\eta)}\pi=\frac12+\frac{\arcsin(2\eta)}\pi\le\frac12+\eta,
\]
where the inequality uses $\sin t\ge2t/\pi$ for $t\in[0,\pi/2]$, with $t=\arcsin(2\eta)$.

Every middle edge is a \pe{}, and therefore at most $(1/2+\eta)m$ middle edges change their input signs in expectation. Short and far edges keep their input signs, and there are $B$ bad edges in total.
\end{proof}

\subsection{Violations}\label{sec:violations}

A \emph{violation} is a triangle with exactly two edges of sign $+1$ under $H$. The \emph{weight} of a triangle $Q$ is
\[
  \wt(Q)=\sum_{uv\in\binom Q2}\frac1{\max\{D_u,D_v\}}.
\]
Let $W$ be the expected total weight of the violations without a bad edge. A wide triangle $Q=\{u,v,w\}$ is \emph{covered} if its three nodes have the same reference $T\ne\bot$, where possibly $T\ne Q$. \emph{A covered triangle is never a violation.} Indeed, all its edges are middle, so for $a=a_T$,
\[
  H_{uv}H_{vw}H_{wu}=\sigma_{ua}^2\sigma_{va}^2\sigma_{wa}^2=1.
\]

\begin{lemma}[Middle edges in violations]\label{lem:two-middle}
Every violation without a bad edge has at least two middle edges.
\end{lemma}
\begin{proof}
If the violation has a short edge, then by \cref{lem:geometry}(v) its other two edges are both short, both middle, or both far. Both short gives three signs $+1$, and both far gives two signs $-1$. So both are middle. Otherwise, all its edges are middle or far, and far edges have sign $-1$. So its two edges of sign $+1$ are middle.
\end{proof}

By \cref{lem:two-middle}, every violation without a bad edge is a wide triangle or belongs to the set $\mathcal Q$ of triangles that are not wide, have no bad edge, and have at least two middle edges.

\begin{lemma}[Weights at an edge]\label{lem:edge-weights}
The following hold.
\begin{enumerate}[label=\textup{(\roman*)}]
  \item For every node $v$, we have $\sum_{w\in N^\md_v}1/D_w\le2$.
  \item For every middle edge $uv$, the wide triangles containing $u$ and $v$ have total weight at most $3$.
  \item For every middle edge $uv$, the triangles of $\mathcal Q$ containing $u$ and $v$ have total weight at most $8$.
\end{enumerate}
In particular, the triangles of $\mathcal Q$ have total weight at most $4m$.
\end{lemma}
\begin{proof}
\textup{(i)} No three nodes of $N^\md_v$ are pairwise far. Otherwise, let $\mathbf p,\mathbf q,\mathbf r$ be the sign vectors of their edges to $v$. By \cref{lem:geometry}(iii),
\[
  2=\|2\mathbf p\|\le\|\mathbf p+\mathbf q\|+\|\mathbf p+\mathbf r\|+\|\mathbf q+\mathbf r\|\le3\gamma,
\]
a contradiction. Let $y\in N^\md_v$ minimize $D_y$ (we may assume $N^\md_v\ne\emptyset$, since otherwise the claim is trivial). At most $D_y$ nodes of $N^\md_v$ are not far from $y$, and each of them contributes at most $1/D_y$. Let $r$ be the number of the remaining nodes of $N^\md_v$. They are all far from $y$, so no two of them are far from each other. Thus each of them has $D_w\ge r$, since $D_w$ counts $w$ itself. So each of the two groups contributes at most $1$.

\textup{(ii)} All edges of a wide triangle $T$ are middle. Every edge of $T$ has an endpoint $a$ with $m_a\ge m_2(T)$, and $D_a>m_a$, so $\wt(T)\le3/m_2(T)$. The third node of a wide triangle containing $u$ and $v$ is a middle neighbor of both, so there are at most $\min\{m_u,m_v\}$ such triangles $T$. Each of them has $m_2(T)\ge\min\{m_u,m_v\}$.
Thus the total weight of these triangles is at most
$\min\{m_u,m_v\}\cdot 3/\min\{m_u,m_v\}=3$.

\textup{(iii)} Let $Q=\{u,v,w\}\in\mathcal Q$. Since $Q$ has a second middle edge, w.l.o.g. $w\in N^\md_v$. The two edges of $Q$ at $v$ contribute at most $1/D_v$ each, and $uw$ contributes at most $1/D_w$. Since $m_v<D_v$, part~(i) gives
\[
  \sum_{w\in N^\md_v}\left(\frac2{D_v}+\frac1{D_w}\right)\le2+2=4.
\]
Interchanging $u$ and $v$ proves~(iii).
Summing (iii) over all middle edges counts each triangle of $\mathcal Q$ at least twice, which gives the last claim.
\end{proof}

\begin{lemma}[Uncovered wide triangles]\label{lem:uncovered}
The uncovered wide triangles have total weight at most
\[
  3p_\bot m+\left(\frac{18}{p_\bot}+18\right)B.
\]
\end{lemma}
\begin{proof}
An uncovered wide triangle has nodes with different references, or all three of its nodes are unassigned.

\paragraph{Different references.} If the references of the three nodes are not all equal, then at least two edges of the triangle have endpoints with different references, and these edges are middle. We charge half of the weight of the triangle to each of two such edges. By \cref{lem:edge-weights}(ii), every middle edge receives at most $3/2$, so these triangles have total weight at most $\frac32m_{\ne}$.
By \cref{lem:local-search}(i), this is at most $3p_\bot m$.

\paragraph{Unassigned nodes.} We charge every wide triangle $T\subseteq U$ to a corner $a$ of $T$ maximizing $B_a$, breaking ties arbitrarily. Fix a node $a$ that receives a charge. Among the triangles charged to $a$, let $T^*$ minimize $m_2(T^*)$. 
Every edge of a triangle $T$ charged to $a$ has an endpoint $x$ with $m_x\ge m_2(T)\ge m_2(T^*)$, and $D_x>m_x$, so $\wt(T)\le3/m_2(T^*)$.
Moreover, \eqref{eq:unassigned} gives
\[
  \sum_{v\in A_{T^*}}m_v\le\frac{2m_2(T^*)\,|B_{T^*}|}{p_\bot}.
\]
Consider a wide triangle $T = \{a,u,v\}$ charged to $a$. The nodes $u$ and $v$ are unassigned, and they have middle edges to the corner $a$ of $T^*$. By the definition of $S_{T^*}$, both lie in $A_{T^*}\cup B_{T^*}$.

If $u,v\in A_{T^*}$, then $uv$ is a middle edge inside $A_{T^*}$.
The number of such edges is at most $\frac12\sum_{v\in A_{T^*}}m_v$. So these triangles have total weight at most
\[
  \frac3{m_2(T^*)}\cdot\frac12\sum_{v\in A_{T^*}}m_v\le\frac{3|B_{T^*}|}{p_\bot}.
\]
Otherwise, $T$ contains a middle edge from $a$ to $B_{T^*}$. There are at most $|B_{T^*}|$ such edges, so by \cref{lem:edge-weights}(ii) these triangles have total weight at most $3|B_{T^*}|$.

Since $T^*$ is charged to $a$, we have $|B_{T^*}|\le\sum_{b\in T^*}B_b\le3B_a$. Thus the total weight charged to $a$ is at most $(9/p_\bot+9)B_a$. Summing over $a$ and using $\sum_aB_a=2B$ proves the lemma.
\end{proof}

\begin{lemma}[Weight of violations]\label{lem:weight}
We have
\[
  W\le\left(19p_\bot+120\gamma\right)m+\left(\frac{18}{p_\bot}+18\right)B.
\]
\end{lemma}
\begin{proof}
By \cref{lem:two-middle}, every violation without a bad edge is a wide triangle or belongs to $\mathcal Q$. If it is a wide triangle, it is uncovered, and \cref{lem:uncovered} bounds the total weight of the uncovered wide triangles by $3p_\bot m+\left(\frac{18}{p_\bot}+18\right)B$. We split $\mathcal Q$ according to the references of the three nodes.

\paragraph{Different references.} The middle edges of a triangle of $\mathcal Q$ connect its three nodes. So if the references are not all equal, some middle edge of the triangle has endpoints with different references. By \cref{lem:edge-weights}(iii) and \cref{lem:local-search}(i), these triangles have total weight at most $8m_{\ne}\le16p_\bot m$.

\paragraph{Equal references.} We show that every remaining triangle $Q\in\mathcal Q$ is a violation with probability at most $30\gamma$. By \cref{lem:edge-weights}, this class contributes at most $30\gamma\cdot4m=120\gamma m$ to $W$, which proves the lemma.

Suppose first that all three edges of $Q$ are middle. If the common reference is $T\ne\bot$, then the product of the three signs is $+1$, as for covered triangles, and thus $Q$ is not a violation. If the common reference is $\bot$, then $H=\sigma$ on $Q$. Since $Q$ is not wide, every two of its sign vectors are at distance at most $20\gamma$. By \eqref{eq:hyperplane}, every two of its signs differ with probability at most $10\gamma$. A violation requires two different signs, so a union bound over the three pairs suffices.

Now suppose that $Q$ has two middle edges $vu,vw$ and a short or far edge $uw$. Let $a=a_T$ if the common reference is $T\ne\bot$, and $a=v$ if it is $\bot$. In both cases,
\[
  H_{vu}H_{vw}=\sigma_{ua}\sigma_{wa}.
\]
Indeed, in the first case the two factors $\sigma_{va}$ cancel, and in the second case both middle edges keep their hyperplane signs. Moreover $H_{uw}=\sigma_{uw}$. So $Q$ is a violation only if $\sigma_{ua}\sigma_{wa}\ne H_{uw}$.

We show that we can assume $ua$ and $wa$ are both middle, as otherwise we would have $\sigma_{ua}\sigma_{wa}=H_{uw}$. If the common reference is $\bot$, both are middle since $a=v$.
So let the common reference be $T\ne\bot$. If $a\in\{u,w\}$, then $\sigma_{aa}=+1$ gives $\sigma_{ua}\sigma_{wa}=\sigma_{uw}=H_{uw}$. Otherwise, neither $ua$ nor $wa$ is bad, since $u,w\in S_T$. If $uw$ is short, then $ua$ and $wa$ have the same type by \cref{lem:geometry}(v). If $uw$ is far, then they are both middle or one is short and the other far, by \cref{lem:wide}(iii). In both cases, if one of them is not middle, then $\sigma_{ua}\sigma_{wa}=H_{uw}$.

Finally, suppose that $ua$ and $wa$ are both middle. \Cref{lem:geometry}(ii) for short $uw$ and \cref{lem:geometry}(iii) for far $uw$, applied to the triangle $uwa$, give $\|\sv_{ua}-H_{uw}\sv_{wa}\|\le\gamma$. 
Notice that $\Pr[\sigma_{ua}\sigma_{wa}\ne H_{uw}] = \Pr[\sigma_{ua}\ne H_{uw}\sigma_{wa}]$.
By \eqref{eq:hyperplane}, we get $\Pr[\sigma_{ua}\sigma_{wa}\ne H_{uw}]\le\gamma/2$.
\end{proof}

We are now ready to prove our approximation:

\begin{proof}[Proof of \cref{lem:sdp-rounding}]
We run \cref{alg:sdp}. Condition on $H$. By van Zuylen and
Williamson~\cite[Theorem~3.1 and Remark~3.1]{deterministicPivoting}, the expected
number of disagreements of \textsc{Pivot} with $H$ is at most
the sum of any nonnegative edge budgets such that the three
edges of every violation have total budget at least $3$.

Let $N_v=\{u:H_{uv}=+1\}$ and $h_v=|N_v|$. Notice that
$1\le h_v\le D_v$, as far edges $e$ have $H_e=-1$. We assign budgets as follows.
\begin{itemize}
  \item Every violation contributes $110/\max\{D_u,D_v\}$
  to each of its edges $uv$.
  \item Every node $v$ contributes $(D_v/h_v-1)/47$
  to each incident edge of sign $+1$.
\end{itemize}

Fix a violation $Q$ and let $v\in Q$ maximize $D_v$.
We claim that every $z\in N_v$ completes a violation with
some edge of $Q$. If $z\in Q$, take the edge opposite $z$.
If $z\notin Q$ and $Q\subseteq N_z$, take the negative edge
of $Q$. Otherwise, $N_z\cap Q$ is a nonempty proper subset
of $Q$. Since the two positive edges of $Q$ under $H$ connect its three
nodes, one of them crosses the cut $(N_z,V\setminus N_z)$
and thus forms a violation with $z$.

These $h_v$ contributions (one for each $z\in N_v$) to the edges of $Q$ are distinct
and each is at least $110/D_v$. Moreover, $v$ is incident
to at least one positive edge of $Q$. Thus the total budget
of $Q$ is at least
\[
  110\frac{h_v}{D_v}+\frac1{47}\left(\frac{D_v}{h_v}-1\right)
  \ge 2\sqrt{110\frac{h_v}{D_v}\cdot \frac1{47}\frac{D_v}{h_v}}-\frac1{47} = 2\sqrt{\frac{110}{47}} - \frac1{47}>3,
\]
by the arithmetic mean–geometric mean inequality.

Summing the budgets, the expected number of disagreements of our output clustering $\mathcal{C}$
with $H$, conditioned on $H$, is at most
\[
  110\sum_Q\wt(Q)+\frac{1}{47}\sum_v (h_v-1)(\frac{D_v}{h_v}-1) \le 
  110\sum_Q\wt(Q)+\frac1{47}\sum_v(D_v-h_v),
\]
where $Q$ ranges over all violations.

Every bad edge $uv$ has sign $-1$ under $H$, so the third
node of any violation containing $uv$ belongs to
$N_u\cap N_v$. Thus there are at most $\min\{D_u,D_v\}$
such violations, each of weight at most $3/\min\{D_u,D_v\}$.
Hence the expected total weight of all violations is at most
$W+3B$.

Furthermore, $\sum_v(D_v-h_v)$ counts every bad edge and
every middle edge of sign $-1$ twice. Taking expectations
and adding the cost of the signing, \cref{lem:sign-changes}
gives
\[
  \E[\obj(\cl)]
  \le \left(\tfrac12+\eta\right)m+B
  +110(W+3B)+\frac{(1+2\eta)m+2B}{47}.
\]

For $p_\bot=10^{-6}$ and $\gamma=5\cdot10^{-8}$,
\cref{lem:weight} gives
$W\le0.000025\,m+18\,000\,018\,B$. Thus
\[
  \E[\obj(\cl)]
  \le 0.5241\,m+2\cdot10^9B
  \le 1.05\obj(x)+2\cdot10^9B.
\]
The last step uses $\obj(x)\ge(\frac12-\eta)m$, as
every middle edge is a \pe{} at distance at least
$\frac12-\eta$.
\end{proof}

\section*{Acknowledgements}
We used ChatGPT extensively in developing the algorithms and
proofs in this paper. The work on the $4/3$ rounding
began in October 2026, when we studied the recent preprint of García-Soriano and
Schohn~\cite{GS26} and realized that their argument allowed
much more general functions. We parametrized the analysis
and reduced the problem to finding suitable functions for
the triangle inequalities. However, we found a $1.35$
obstruction for this framework and put it aside for more than
a month.

In early December 2026, we revisited the problem and asked
ChatGPT what would happen if we ran cluster-based and pivot-based
rounding sequentially, instead of running them separately
and taking the better clustering. Its initial proposal used
a seemingly completely different cluster-based method.
We then asked ChatGPT to reach $4/3$ using this
approach. Successive versions reached approximation ratios of $1.34325$, $1.34075$,
and $1.3375$, but it then seemed stuck.

At that point we brought back an observation we had obtained in August 2026, while studying a different variant of \CC{}.
Translated into our current setting: in order to obtain a $4/3$ approximation, it suffices to consider
instances admitting an optimal cluster LP solution with
$x_e<7/8$ on positive edges and
$x_e>1/8$ on negative edges. After we supplied this
observation, ChatGPT proposed modifications to the remaining
fractional solution that made the $4/3$ analysis work.
The original algorithm was again unnecessarily complicated,
with several operations including sign flips and variants
of node moves. We understood their roles and simplified
them until only the node moves in the present paper remained.
During this simplification, we also realized that its
intricate cluster-based phase was equivalent to running the usual cluster-based
rounding for a Poisson number of steps. Finding simpler
functions and rewriting the proof took many further iterations.

Improving over $4/3$ was more straightforward.
We only asked if combining the $4/3$ approximation with some other combinatorial approach could help, and it came up with the new SDP.
The original algorithm was horrible, so we understood it and figured that a big part of it was implicitly solving a Uniform Metric Labeling instance with an ad-hoc approach and without properly naming the problem.
Simplifying was then straightforward; our local search approach is a restriction of the local search algorithm of~\cite{boykov} for Uniform Metric Labeling.
Similarly, the final rounding of $H$ was performed through an ad-hoc approach, without making clear what particular properties of the signing $H$ this approach was leveraging.
We figured that it can be replaced with the standard $\textsc{Pivot}$~\cite{ACN08}.

\bibliographystyle{alpha}
\bibliography{references}

\appendix

\section{Missing proofs from the Rounding of the Cluster LP}\label{app:verification}

\subsection{Budget Derivatives}\label{app:derivatives}
\begin{proof}[Proof of \cref{lem:budgets}]
For the positive budget, we have
\[
 b_0''(x)=\frac{16}{7}-\frac{16}{25}+\frac{48}{25}x
 \in(0,4)
 \qquad\left(0\le x\le\frac{5}{6}\right).
\]
Thus $b_0'$ is increasing, with
\[
 b_0'(0)=\frac{442}{525}>\frac{3}{4},
 \qquad
 b_0'\left(\frac{5}{6}\right)=\frac{72}{25}<3.
\]
The latter equals the slope of the linear continuation after $\frac{5}{6}$, so
$b^+$ is continuously differentiable and satisfies (ii).
It is increasing, and direct substitution gives
\[
 0=b^+(0)\le b^+(x)\le b^+(1)<2,
\]
proving (i) for positive edges.
For the negative budget, write
\[
 B(y)=b^-(1-y)
 =y\left[3\left(1-\frac{3}{10}y\right)^2
          -\frac{(1-13y)_+^2}{16}\right].
\]
The second term and its first derivative vanish at
$y=\frac{1}{13}$, so $B$ is continuously differentiable.
Away from this breakpoint,
$$
 B''(y)=-\frac{18}{5}+\frac{81}{50}y+
 \begin{cases}
 \frac{13}{4}\left(1-\frac{39}{2}y\right),
       &0<y<\frac{1}{13},\\
 0,    &\frac{1}{13}<y<1.
 \end{cases}
$$
Each piece is affine, and checking its endpoint values gives
$-6<B''(y)<0$. Consequently, $B'$ decreases from
$B'(0)=\frac{47}{16}$ to $B'(1)=\frac{21}{100}$.
Since $(b^-)'(x)=-B'(1-x)$, this proves (ii) for negative edges.
Moreover, $B$ is increasing, so
\[
 0=B(0)\le B(y)\le B(1)=\frac{147}{100}<2,
\]
proving (i).

Finally, both first derivatives are continuous and have
derivative bounded in absolute value by $6$ on each smooth
piece. Applying the mean value theorem on these pieces and
adding across any breakpoint proves (iii).
\end{proof}

\subsection{The Two Inequalities for Partial Cluster-Based Rounding}\label{app:prefix}

Recall $Q(x)=e^{-\lambda(1+x)}$ and $\lambda=\frac{2}{3}\log\frac{16}{7}$.
Both proofs use the convex function
\[
 A(x)=\frac{2}{3}\int_0^\lambda e^{(1+x)s}\,ds
     =\frac{2(Q(x)^{-1}-1)}{3(1+x)}.
\]
Dividing the left-hand side of \eqref{prefneed} by $Q(x)$ gives
\begin{equation}\label{eq:prefix-divided}
 x\left(\frac{4}{3}+(2x-1)A(x)\right)-b^+(x), \qquad
 (1-x)\left(\frac{4}{3}+(2x+\frac{1}{2})A(x)\right)-b^-(x),
\end{equation}
for positive and negative edges respectively.
We have $e^\lambda=\left(\frac{16}{7}\right)^{\frac{2}{3}}<\frac{33}{19}$ by cubing, so $Q(x)>\frac{1}{4}$.
It thus suffices to lower bound each expression by $\frac{d^\sigma(x)}{2500}$.

\begin{proof}[Proof of Claim~\ref{clm:prefix-plus}]
The choice of $\lambda$ gives $A(\frac{1}{2})=\frac{4}{7}$, while $A(0)<\frac{28}{57}$.
The secant slope from $\frac{1}{2}$ is smallest at $x=0$ by convexity. Thus, for $x\ne \frac{1}{2}$,
\[
 \frac{A(x)-A(\frac{1}{2})}{x-\frac{1}{2}}
 \ge 2\big(A(\frac{1}{2})-A(0)\big)>\frac{64}{399}.
\]
Also $b^+\le b_0$, since the expansion of $b_0$ about $\frac{5}{6}$ adds
positive quadratic and cubic terms to the linear continuation for
$x>\frac{5}{6}$. Substituting into \eqref{eq:prefix-divided} gives at least
\[
 \left(\frac{128}{399}-\frac{8}{25}\right)x(x-\frac{1}{2})^2
 =\frac{8}{9975}d^+(x).
\]
Since $\frac{8}{9975}>\frac{1}{2500}$,
this proves the claim.
\end{proof}

\begin{proof}[Proof of Claim~\ref{clm:prefix-minus}]
The convex function $f(t)=\int_0^1 e^{ts}\,ds$ satisfies
$f(1)=e-1$ and $f'(1)=1$. Its tangent at $1$ gives
\[
 A(x)=\frac{2\lambda}{3}f(\lambda(1+x))
 \ge \frac{2\lambda}{3}\big(e-2+\lambda(1+x)\big)
 >0.466+0.2024x,
\]
because $e>2.718$ and
$\lambda>0.551$.
Since $b^-(x)\le 3(1-x)(\frac{7+3x}{10})^2$, put $t=x-\frac{5}{6}\le\frac{1}{6}$ and use
\[
 \frac{4}{3}+\left(2x+\frac{1}{2}\right)(0.466+0.2024x)
             -3\left(\frac{7+3x}{10}\right)^2
 =\frac{337}{2500}t^2-\frac{4}{1875}t+\frac{17}{18000}\ge\frac{53}{90000}>\frac{1}{2500}.
\]
Multiplication by $1-x=d^-(x)$ proves the claim.
\end{proof}

\section{Parameters and Verification of the Local Inequalities}
\label{app:triangle-weights}

To prove \cref{lem:local-inequalities}, we show that every ordinary
or degenerate triangle $T$ satisfies
\[
 P(T):=\Delta(T)-\cost(T)-h_{\mathrm{move}}(T)-h_{\mathrm{var}}(T)\ge0.
\]
Here $z$ is the current fractional cover, so $z_S\ge0$ and
$\sum_{S\ni w}z_S=1$ for every node $w$.

\subsection{The Charging Parameters}

Write $x=x_e$, $y_e=1-x_e$, $\bar x=\min\{x,\frac{5}{6}\}$ and
$r_+=\max\{r,0\}$. Put
\[
 a=\left|\bar x-\frac{1}{2}\right|,
 \qquad K=\frac{5}{7},\qquad
 c=\frac{8}{47}\left(1+\frac{4}{3}K^2\right),\qquad
 \gamma=\frac{32}{21}.
\]
On a positive edge, we take
$$
 \begin{aligned}
 \mu_e&=\frac{7}{22}(1-2x)_+^4,\qquad
 \beta_e=3x(1-2x)_+,\qquad \rho_e=\frac{3}{2}a,\\
 \alpha_e&=
 \begin{cases}
 a^2+4x^2\big(1+(1+2K)a\big),&x<\frac{1}{2},\\
 1-3a(1-2Ka),&x\ge\frac{1}{2}.
 \end{cases}
 \end{aligned}
$$
On a negative edge, we take
$$
 \mu_e=cx^2,\qquad \alpha_e=-K,\qquad \beta_e=\rho_e=0.
$$
Since $a\le\frac{1}{2}$ and $\max\{c,\frac{7}{22}\}<\frac{1}{3}$,
we have $0\le\mu_e\le\frac{1}{3}$ and $0\le\rho_e\le\frac{3}{4}$.
The variance argument allows either sign for $\alpha_e$ and $\beta_e$.

\subsection{Evaluating the Local Inequalities}
For pivot $w$, we sample $S\ni w$ with probability $z_S$ and draw
$U$ uniformly from $(0,1)$, independently of $S$. For an incident edge
$e=wu$, $u$ belongs to $S$ with probability
$y_e$.
Recall that a positive edge is short if $x<\frac{1}{2}$ and long otherwise, and
$t_e$ is zero on long positive edges and one on all other edges.
The difference $s_e$ between the inclusion probabilities inside and
outside $S$ is
\[
 s_e=\begin{cases}
 \frac{4x^2(13-12x)}{7},&e\in E^+,\ x<\frac{1}{2},\\
 \frac{13+2(5-6x)_+^2}{21},&e\in E^+,\ x\ge\frac{1}{2},\\
 1-\frac{3}{10}(1-x),&e\in E^-.
 \end{cases}
\]
The short branch increases from zero to one, since its derivative is
$\frac{8x(13-18x)}{7}$. The long branch decreases from one to $\frac{13}{21}$.
Thus $s_e\in[0,1]$. If $X$ indicates membership in $S$, the
conditional inclusion probability is $t_e(1-s_e)+s_eX$.
These conditional marginals are preserved when positive neighbors
use the same threshold, since both $U$ and $1-U$ are uniform.

Let $M_e$ be the probability that $u$ joins
the cluster when $w$ is the pivot, averaging over $S$ and the
remaining randomness. Since $\Pr[u\in S\mid w\text{ is the pivot}]=y_e$,
we obtain
$$
 M_e:=\Pr[u\in C\mid w\text{ is the pivot}]
     =t_e(1-s_e)+s_ey_e.
$$
The dependence introduced by the shared threshold enters only when
we calculate the joint inclusion probabilities below.
Fix $T=\{u,v,w\}$ and write $Y=y_{uvw}=\sum_{S\supseteq T}z_S$.
For pivot $w$, put $e=uv$, $f=wu$ and $g=wv$, exchanging
$u,v$ if necessary so that $x_f\le x_g$. Write $M_{f,g}$ for the
probability that both $u$ and $v$ join the cluster. If either incident
edge is negative, the choices are independent given $S$. Multiplying
the conditional probabilities and using $\Pr[u,v\in S\mid w\text{ is the pivot}]=Y$ gives
$$
M_{f,g}=M_fM_g+s_fs_g(Y-y_fy_g).
$$
On a short positive edge $f$, a node outside $S$ joins if $U<1-s_f$.
On a long positive edge $g$, a node in $S$ joins if $1-U<s_g$.
If both incident edges are positive, the common threshold gives
$$ 
 M_{f,g}=\begin{cases}
 1-x_fs_f-x_gs_g+s_f(x_f+x_g-1+Y),&f,g\text{ short},\\
 s_gY+(s_g-s_f)_+(y_g-Y),&f\text{ short},\ g\text{ long},\\
 s_gY,&f,g\text{ long}.
 \end{cases}
$$
Indeed, for two short edges, both nodes stay out precisely when
both are outside $S$ and $U\ge 1-s_f$, since $s_f\le s_g$.
Inclusion--exclusion gives the first line. For two long edges,
both must belong to $S$ and $1-U<s_g$, since $s_g\le s_f$.
In the mixed case, $v$ must belong to $S$. If $u$ also belongs to
$S$, both join with probability $s_g$. Otherwise, both join precisely
when $1-s_g<U<1-s_f$, an interval of length $(s_g-s_f)_+$.

\paragraph{Cost, budget and charges.}
Recall that the budgets in \eqref{bud} can be written as
\[
 \begin{aligned}
 b^+(x)&=\bar x\left(\frac{4}{3}+\frac{8}{7}\left(\bar x-\frac{1}{2}\right)
           +\frac{8}{25}\left(\bar x-\frac{1}{2}\right)^2\right)
           +\frac{72}{25}(x-\bar x),\\
 b^-(x)&=(1-x)\left[3\left(\frac{3x+7}{10}\right)^2
            -\frac{(13x-12)_+^2}{16}\right].
 \end{aligned}
\]
With $b_e=b^{\sigma_e}(x_e)$ and $b'_e=(b^{\sigma_e})'(x_e)$, the two charges use
\[
 \begin{aligned}
 H_e(T)&=\begin{cases}
 \min\left\{3x_e,\frac{(x_f-x_g)(b'_f-b'_g)}{2x_e}\right\},
            & e\in E^+,\ x_e>0,\\
 0,         & e\in E^+,\ x_e=0,\\
 -Y(b'_f+b'_g),& e\in E^-,
 \end{cases}\\
 V_{f,g}&=(\alpha_f\alpha_g+\beta_f\beta_g)(Y-y_fy_g)+\gamma\big(\min\{\rho_f,\rho_g\}-\rho_f\rho_g\big)
                (Y-t_fy_g-t_gy_f+t_ft_g).
 \end{aligned}
\]
The edge $e$ releases its budget with probability $M_f+M_g-M_{f,g}$.
Its expected cost is $M_f+M_g-2M_{f,g}$ if positive and $M_{f,g}$ if
negative. Writing $\isneg{e}=\1[e\in E^-]$ and summing over pivots gives
\begin{equation}\label{eq:app-local-triangle-residual}
 P(T)=\sum_{e\in\binom T2}\Big[
 (b_e-1+\isneg{e})(M_f+M_g)+(2-3\isneg{e}-b_e)M_{f,g}+\mu_e H_e(T)-\frac{4}{3}V_{f,g}\Big],
\end{equation}
where $f,g$ are the other two edges of $T$, ordered by distance.

For a degenerate triangle $e$, the two choices of pivot give the same cost and
each releases $b_e$. With $d_e=x_e(x_e-\frac{1}{2})^2$ on positive edges
and $d_e=y_e$ on negative edges, this gives
\begin{equation}\label{eq:app-local-pair-residual}
 \begin{aligned}
 \frac{P(e)}{2}
 &=b_e-(1-\isneg{e})(1-M_e)-\isneg{e}M_e
    -\frac{d_e}{4}-\isneg{e}\mu_e y_e b'_e-\frac{2}{3}V_{e,e},\\
 V_{e,e}&=(\alpha_e^2+\beta_e^2)x_ey_e+
 \gamma\rho_e(1-\rho_e)\big(t_ex_e+(1-t_e)y_e\big).
 \end{aligned}
\end{equation}

\subsection{Verification}

We verify that the residuals in
\eqref{eq:app-local-triangle-residual} and
\eqref{eq:app-local-pair-residual} are nonnegative throughout
their feasible domains.

\paragraph{The feasible domain.}
Order the distances as $x_1\le x_2\le x_3$, keeping each sign
with its edge. The feasible data are exactly
\begin{equation}\label{eq:app-local-domain}
 0\le x_1\le x_2\le x_3\le1,\qquad
 x_3\le x_1+x_2,\qquad
 (1-x_1-x_2)_+\le Y\le1-x_3.
\end{equation}
Indeed, restricting the cover to $T$ gives weight $Y$ on $T$,
$1-x_e-Y$ on each pair $e$, and $x_f+x_g-1+Y$ on the singleton
at the common endpoint of $f,g$. These weights sum to one at
each node and are nonnegative exactly under
\eqref{eq:app-local-domain}.

\paragraph{Reducing the verification.}
For fixed distances, the triangle residual ($P(T)$) is affine in $Y$,
since $M_{f,g}$, $H_e(T)$ and $V_{f,g}$ are affine in $Y$.
Its minimum over the feasible interval therefore occurs at an
endpoint. It suffices to check $Y=(1-x_1-x_2)_+$ and $Y=1-x_3$.

We may also restrict to strictly positive distances, avoiding
division by zero in $H_e(T)$.
If $x_1=0<x_2$, feasibility forces $x_2=x_3$ and $Y=1-x_3$.
Replace $x_1$ by $\varepsilon\in(0,x_2]$, keeping the other
data fixed. The data remain feasible, and if the zero-distance
edge is positive, its move term remains zero because $x_2=x_3$.
If all distances vanish, use three distances $\varepsilon$
and $Y=1-\varepsilon$ instead.
Along these paths, every term converges to its specified
boundary value, so nonnegativity extends to zero distances.
At $x_e=\frac{1}{2}$, the positive branches agree:
although $t_e$ changes, $s_e=1$ and $\rho_e=0$ make this
change immaterial to the residual.

Finally, we partition the distance domain at the function
breakpoints and at $x_1+x_2=1$, and clear positive denominators.
The remaining non-polynomial terms are minima and maxima
of polynomials. We absorb their coefficients into the arguments,
exchanging minima and maxima when the coefficient is negative.
For example, for polynomials $B,F,G$,
\[
 B+\min\{F,G\}\ge0
 \iff B+F\ge0 \text{ and } B+G\ge0,
\]
whereas
\[
 B+F\ge0 \text{ or } B+G\ge 0 \iff B+\max\{F,G\}\ge0.
\]
Therefore, it only remains to check a few polynomial inequalities.
\paragraph{Computer-assisted verification.}
After the reductions above and clearing positive denominators,
we obtain polynomial inequalities $P(x_1,x_2,x_3)\ge0$ for
ordinary triangles, on subregions of
\[
 0\le x_1\le x_2\le x_3\le1,\qquad x_3\le x_1+x_2.
\]
For degenerate triangles, we obtain polynomial inequalities
$P(x)\ge0$ on subintervals of $[0,1]$.

But these inequalities must hold over a continuous domain.
We therefore use a sufficient certificate for polynomial
nonnegativity: nonnegative coefficients in simplex coordinates. In other words, we divide the domain into tetrahedra (intervals for the degenerate inequality) and express each point as a weighted average of
the vertices. The weights are nonnegative and sum to one.
Using this identity, we rewrite the polynomial in these weights.
If all coefficients are nonnegative, the polynomial is
nonnegative throughout the region.

For example, consider $P(x)=x^2-x+1$ on $[0,1]$.
Put $s=1-x$ and $t=x$, so $s,t\ge0$ and $s+t=1$. Then
\[
 P(x)=t^2-t(s+t)+(s+t)^2=s^2+st+t^2\ge0.
\]
Our code\footnote{The code and instructions are available at
\url{https://github.com/sinaazizeddin/cc-verification}.} finds and checks such certificates,
subdividing further when necessary. All checks succeed.

\section{Simultaneously solving the Sign SDP and the Cluster LP}
\label{app:solvingTheClusterLP}

In this section we show how \cref{lem:common} follows from the
machinery of~\cite{CCLLNV24arxiv}.

\common*
\begin{proof}
The authors of~\cite{CCLLNV24arxiv} show in their Section~4.1
that, using their Theorem~13 and Claim~23, they can write an LP
of size $n^{\mathrm{poly}(1/\eps)}$ (the Bounded Sub-Cluster LP)
that admits an integral solution corresponding to a clustering
of cost at most $(1+O(\eps))\opt$.

We augment their LP with the constraints of the sign SDP,
using the same distance variables $x$.
By \cref{lem:integral}, the aforementioned clustering is also
feasible for the resulting SDP.
Thus, we can compute a solution with
$\obj(x)\le(1+O(\eps))\opt$ in polynomial time.

We now follow their Sections~4.2 and~4.3 to obtain a solution
$(z,\hat x)$ to the cluster LP.
We make only one modification.
In their Section~4.3, we use $\delta=\eps/n^2$ instead of
$\eps$ and instead of $\eps_1$, and increase the number of
samples so that the probability of failure is at most $\delta$.
This increases the running time by only a polynomial factor.
We note that in Section~4.2 we keep $\eps_1=\eps^3$, as defined in~\cite{CCLLNV24arxiv}.

If their procedure fails to produce a feasible solution to
the cluster LP, we return the solution corresponding to the
clustering where all nodes are singletons.

Using their notation, there exist $y_\emptyset, \mathrm{err}_{uv}, E_{\mathrm{adm}}$ such that $y_\emptyset \ge 1$ (from their Lemma~25), $\mathrm{err}_{uv}\ge 0$ (from the definition just before their Lemma~25), and 
\[
  y_\emptyset\sum_{uv\in\binom V2}\mathrm{err}_{uv}
  \le O(\eps_1)|E_{\mathrm{adm}}|,
  \qquad
  |E_{\mathrm{adm}}|\le O(1/\eps^2)\opt,
\]
by their Lemma~27 and Theorem~13, respectively.

The third-to-last and second-to-last
displayed inequalities in their Section~4 give, respectively,
with probability at least $1-\delta$, simultaneously for
every edge $uv$,
\begin{itemize}
    \item $\hat x_{uv}\le x_{uv}+O(\delta)
    +2y_\emptyset\mathrm{err}_{uv}$,
    \item $1-\hat x_{uv}\le 1-x_{uv}+O(\delta)
    +2y_\emptyset\mathrm{err}_{uv}$.
\end{itemize}

Although they state the first inequality only for positive edges
and the second only for negative edges, neither proof uses the
sign of the edge.
Thus, by their Lemma~27 and Theorem~13,
\[
\begin{aligned}
  \sum_e|\hat x_e-x_e|
  &\le O(\delta)n^2+2y_\emptyset\sum_e\mathrm{err}_e\\
  &\le O(\eps)+O(\eps_1)|E_{\mathrm{adm}}|\\
  &\le O(\eps)+O(\eps^3)\cdot O(1/\eps^2)\opt\\
  &\le O(\eps)\opt.
\end{aligned}
\]
Like the authors, we assume $\opt, |E_{\mathrm{adm}}|\ge1$,
as otherwise the problem is trivial.

Since the sum of absolute differences is always at most $n^2$,
the contribution of the remaining event to the expectation
is at most $\delta n^2=\eps$.

Rescaling $\eps$ by a sufficiently small constant proves the lemma.
\end{proof}

\end{document}